\documentclass[11pt]{article}

\usepackage{fontspec}

\usepackage{arxiv}

\renewcommand{\shorttitle}{Mini Runtime: An Independent NVIDIA GPU User-Mode Runtime}

\usepackage{amsmath,amssymb}
\usepackage{graphicx}
\usepackage{float}     
\usepackage{placeins}  
\usepackage{booktabs,tabularx,longtable,xltabular,multirow,array}
\usepackage{enumitem}
\usepackage[labelsep=colon,font=small]{caption}
\usepackage{tikz}
\usetikzlibrary{arrows.meta,calc,fit,backgrounds,positioning}
\usepackage{pgfplots}
\usepgfplotslibrary{groupplots}
\pgfplotsset{compat=1.17}
\usepackage{xcolor}
\usepackage{listings}
\usepackage{url}
\usepackage[numbers,sort&compress]{natbib}
\usepackage{hyperref}
\usepackage[capitalise,nameinlink]{cleveref}
\usepackage{doi}
\usepackage{microtype}

\hypersetup{colorlinks=true,linkcolor=blue!50!black,citecolor=blue!50!black,urlcolor=blue!50!black}
\renewcommand{\headeright}{}
\renewcommand{\undertitle}{}
\newcommand{\code}[1]{\texttt{#1}}
\setlist{itemsep=0.25ex,topsep=0.6ex,parsep=0pt}
\title{Mini Runtime: Mechanisms and Implementation of\\an Independent NVIDIA GPU User-Mode Runtime}

\author{
  Tianxiao Xia \\
  \\
  \texttt{dov8905@gmail.com}
}

\date{}

\begin{document}
\maketitle

\begin{abstract}
The CUDA Runtime (cudart/libcuda) is closed source. It offers high-level APIs for memory allocation, data copies, streams and events, but there is no public description of how these interfaces interact with the kernel driver (nvidia.ko) underneath, or of how they use NVIDIA Resource Manager (RM) objects, shared memory and GPU command streams to implement their semantics.

open-gpu-kernel-modules publishes the RM ioctl ABI, the object classes and part of the control interface, and open-gpu-doc gives parts of the GPFIFO and pushbuffer formats. Neither explains how cudart/libcuda uses these interfaces: which objects are created and when, how CPU addresses are tied to GPU addresses, or how a channel is set up and used to send commands to the GPU. These partial definitions alone are not enough to reconstruct a complete channel submission independently.

This paper studies NVIDIA Ampere and Blackwell GPUs. Combining the public kernel driver source, hardware documentation and experiments on real devices, it presents an end-to-end model of channel submission that covers the dependencies between RM objects, the three identities of memory (RM handle, CPU VA and GPU VA), the interaction between the GPFIFO queue and the doorbell, and engine binding, synchronization and data copies.

To test this model, we implement Mini Runtime, a runtime that does not depend on the closed-source CUDA libraries. It uses only the RM ioctl ABI published by open-gpu-kernel-modules (nvidia.ko). On an RTX 3060 (Ampere) it covers the complete path from resource initialization to channel command submission, and performs semaphore synchronization and data copies through Inline DMA and the Copy Engine. On an RTX 5060 (Blackwell) it supports QMD 5.0 and directly runs a simple unmodified CUDA program: a minimal kernel is launched, from loading the cubin and building the QMD to reading back the result, and the result matches libcuda. The results show that, on the hardware and driver versions tested, this submission channel can be implemented independently using only the public RM interface. The source code of Mini Runtime is available at \url{https://github.com/DeepGPU/minirt}.
\end{abstract}


\section{Introduction}\label{sec:1}

\subsection{Background}\label{sec:1-1}

In modern heterogeneous systems, NVIDIA GPUs rely on the CUDA software stack to carry work from the application interface down to hardware execution. The component at the centre of this stack that holds the submission logic, the CUDA Runtime (cudart/libcuda), is closed source. From the application's point of view, computation and data transfer appear as high-level APIs such as cudaMemcpy and cudaEventRecord. From the hardware's point of view, the GPU Front-End and the execution engines consume a hardware command stream (the pushbuffer) and descriptors in a ring queue (the GPFIFO). The layer between the application and the hardware has no public description, and its most important part is the submission channel for kernels.

On Linux this submission channel spans three layers: the CUDA Runtime, the kernel driver module (the Resource Manager in nvidia.ko, RM for short) and the hardware. In time it has a distinctive shape: initialization depends on system calls, while the hot path bypasses the kernel.

\begin{enumerate}
  \item Resource initialization (control plane): the CUDA Runtime issues a large number of ioctl calls asking RM to create a hierarchy of management objects (Client, Device, VA Space, TSG, Channel and the various Engine Objects), and to allocate and map the underlying memory (the GPFIFO ring, the USERD control block, the pushbuffer and the completion semaphore). Calls in this phase have explicit request and return parameters.
  \item Steady-state submission (data plane): once the channel has been built, no later operation goes through any explicit submit ioctl. The CPU writes pushbuffer segments and GPFIFO descriptors directly into shared memory that has been mapped into user space with mmap, updates the producer pointer (GPPut) in USERD, and finally writes a work submit token to a specific user-mode doorbell MMIO address to make the hardware fetch the work.
\end{enumerate}

This separation of control plane and data plane is the main difficulty in understanding and independently implementing the channel: object semantics live in ioctl parameters, while the actual submission of work happens in shared memory. System calls alone show no submission at all; memory writes alone do not tell which RM object or which channel a piece of memory belongs to. Analysing the whole submission flow requires relating the two.

Existing public material does not cover this completely. NVIDIA has open-sourced its kernel driver modules (open-gpu-kernel-modules) and published part of its hardware reference manuals (open-gpu-doc)~\cite{nv-open-gpu-kernel-modules,nv-open-gpu-doc}, but these documents only define individual interfaces and fields. They do not give the order, the actual parameters and the constraints needed to combine them into one working submission.

\subsection{Research Questions and Scope}\label{sec:1-2}

The overall question of this paper is: given only the public kernel interface and scattered hardware documentation, can the CUDA submission channel from the API down to the hardware be explained completely, and can it be implemented independently, without relying on the closed-source runtime? We break this down into four research questions.

\begin{enumerate}
  \item Resource model: how are the computing resources of a GPU organized and handed to user space? Which objects, memory and address relations are needed to build a usable command channel, which of them are dependencies that must be satisfied, and which are merely policies that a runtime is free to choose?
  \item Submission protocol: how does user space hand commands to the GPU without entering the kernel, and how does it learn that a command has finished executing? What is the minimal form of this protocol?
  \item Kernel execution: from the compiler output to execution on the hardware, what has to be prepared to launch a kernel, and by which route does each piece reach the hardware?
  \item Sufficiency: is this understanding complete enough to support an independent implementation? Can a runtime that depends only on public interfaces run an unmodified CUDA program and match libcuda in results and performance?
\end{enumerate}

The first three questions are answered in Sections~\ref{sec:4}, \ref{sec:5} and \ref{sec:6}; the fourth is answered by the implementation and experiments in Section~\ref{sec:7}.

The scope of this paper is the complete path from device initialization to the completion of a single kernel, on two hardware generations, Ampere and Blackwell: memory objects and address mappings, channel construction, command submission and completion notification, data copies, and kernel launch with a minimal add kernel as the example. Scheduling policies of CUDA streams, management of multiple channels and a general kernel loader are outside the scope.

\subsection{Contributions}\label{sec:1-3}

This paper makes four contributions.

\begin{enumerate}
  \item An end-to-end model of channel submission on Linux, relating the RM object graph, the three identities of memory, the binding of channel resources, the PB/GPFIFO/USERD/doorbell sequence, engine dispatch and completion.
  \item Using a minimal add kernel as the example, a description of the material and protocol needed to launch a kernel: the necessary fields of the cubin, the layout of the constant banks, the fields of QMD 5.0, the PCAS launch sequence and the completion check.
  \item Mini Runtime (\url{https://github.com/DeepGPU/minirt}), an implementation that uses only the public RM ABI. Real GPU side effects of a semaphore release, an Inline DMA H2D copy and Copy Engine H2D/D2D copies test the object, address, command and completion semantics of the model. We also record the differences between KMD/header ABI versions as a boundary of the implementation.
  \item On Blackwell, a comparison of the results of Mini Runtime and libcuda for the same CUDA program and the same cubin, which validates the kernel launch path.
\end{enumerate}

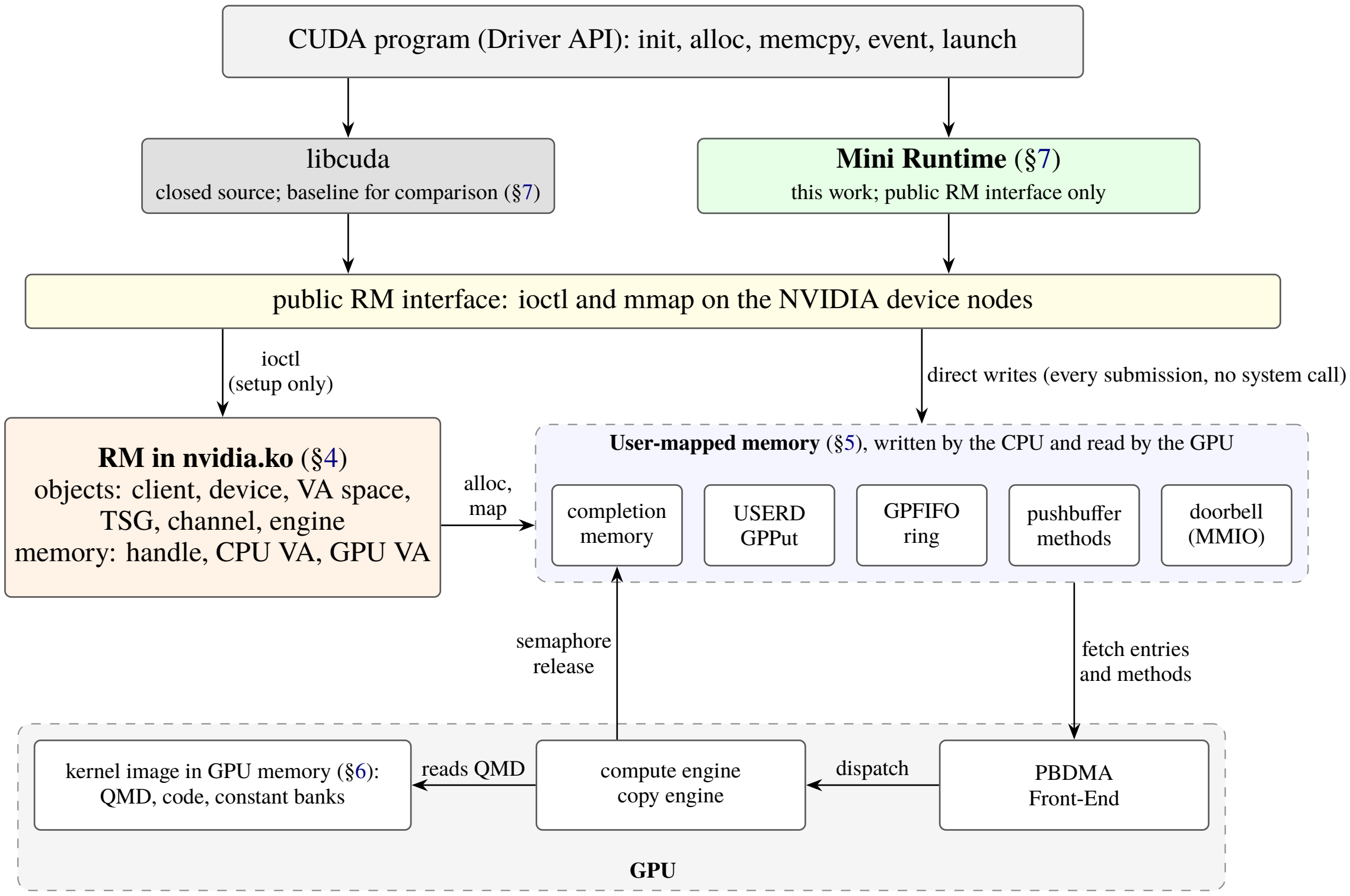
\begin{figure}[htbp]
  \centering
\begin{tikzpicture}[
    font=\footnotesize, >={Stealth[length=1.8mm]}, line width=0.5pt,
    box/.style={draw=black!65, rounded corners=2pt, align=center, inner sep=3pt,
                minimum height=8mm},
    sm/.style={box, fill=white, font=\scriptsize, minimum width=14.5mm, minimum height=9mm},
    grp/.style={draw=black!45, dashed, rounded corners=4pt, inner sep=5pt},
    lbl/.style={font=\scriptsize, inner sep=1.5pt, align=center},
  ]
  \node[box, fill=black!5, minimum width=96mm] (APP) at (7.7, 0)
    {CUDA program (Driver API): init, alloc, memcpy, event, launch};
  \node[box, fill=black!12, minimum width=46mm] (LC) at (4.3, -1.5)
    {libcuda\\{\scriptsize closed source; baseline for comparison (\S\ref{sec:7})}};
  \node[box, fill=green!10, minimum width=56mm] (MR) at (11.0, -1.5)
    {\textbf{Mini Runtime} (\S\ref{sec:7})\\{\scriptsize this work; public RM interface only}};
  \draw[->] (APP.south -| LC) -- (LC.north);
  \draw[->] (APP.south -| MR) -- (MR.north);

  \node[box, fill=yellow!12, minimum width=140mm, minimum height=6mm] (IF) at (7.7, -2.9)
    {public RM interface: ioctl and mmap on the NVIDIA device nodes};
  \draw[->] (LC.south) -- (LC.south |- IF.north);
  \draw[->] (MR.south) -- (MR.south |- IF.north);

  \node[box, fill=orange!10, minimum width=48mm, minimum height=20mm] (RM) at (2.9, -5.2)
    {\textbf{RM in nvidia.ko} (\S\ref{sec:4})\\
     objects: client, device, VA space,\\TSG, channel, engine\\
     memory: handle, CPU VA, GPU VA};
  \draw[->] (IF.south -| RM) -- node[lbl, right] {ioctl\\(setup only)} (RM.north);

  \node[sm] (CM) at (7.3, -5.4)  {completion\\memory};
  \node[sm] (UD) at (9.0, -5.4)  {USERD\\GPPut};
  \node[sm] (GF) at (10.7, -5.4) {GPFIFO\\ring};
  \node[sm] (PB) at (12.4, -5.4) {pushbuffer\\methods};
  \node[sm] (DB) at (14.1, -5.4) {doorbell\\(MMIO)};
  \coordinate (SMT) at (10.7, -4.45);
  \begin{scope}[on background layer]
    \node[grp, fill=blue!4, fit=(CM)(DB)(SMT)] (SM) {};
  \end{scope}
  \node[lbl] at (10.7, -4.5) {\textbf{User-mapped memory} (\S\ref{sec:5}), written by the CPU and read by the GPU};
  \draw[->] (IF.south -| GF) -- node[lbl, right] {direct writes (every submission, no system call)}
    (SM.north -| GF);
  \draw[->] (RM.east |- GF) -- node[lbl, above] {alloc,\\map} (SM.west |- GF);

  \node[sm, minimum width=42mm, minimum height=10mm] (KI) at (2.9, -8.3)
    {kernel image in GPU memory (\S\ref{sec:6}):\\QMD, code, constant banks};
  \node[sm, minimum width=30mm, minimum height=10mm] (EN) at (7.9, -8.3)
    {compute engine\\copy engine};
  \node[sm, minimum width=30mm, minimum height=10mm] (FE) at (12.4, -8.3)
    {PBDMA\\Front-End};
  \coordinate (GT) at (7.7, -9.3);
  \begin{scope}[on background layer]
    \node[grp, fill=black!4, fit=(KI)(FE)(GT)] (GPU) {};
  \end{scope}
  \node[lbl] at (7.7, -9.25) {\textbf{GPU}};
  \draw[->] (SM.south -| FE) -- node[lbl, right] {fetch entries\\and methods} (FE.north);
  \draw[->] (FE.west) -- node[lbl, above] {dispatch} (EN.east);
  \draw[->] (EN.west) -- node[lbl, above] {reads QMD} (KI.east);
  \draw[->] (EN.north -| CM) -- node[lbl, left] {semaphore\\release} (CM.south);
\end{tikzpicture}
  \caption{Overview. A CUDA program runs on either libcuda or Mini Runtime; both reach the GPU through the same public RM interface. Setup goes through RM ioctls (\S\ref{sec:4}). Every submission is written directly to user-mapped memory and the doorbell without a system call (\S\ref{sec:5}). A kernel launch additionally needs a kernel image in GPU memory described by a QMD (\S\ref{sec:6}).}\label{fig:1}
\end{figure}

\subsection{Organization}\label{sec:1-4}

Section~\ref{sec:2} introduces the background and what the public material provides directly. Section~\ref{sec:3} describes our method of analysis. Sections~\ref{sec:4} to~\ref{sec:6} are the core of the paper. Section~\ref{sec:4} presents the RM object model, the initialization process, the RM object graph and the three identities of a memory object. Section~\ref{sec:5} explains which software objects, shared memory and hardware components make up a channel, how a channel is constructed, the submission protocol from pushbuffer to doorbell, and the completion mechanism. Section~\ref{sec:6} builds on the channel and describes the material and protocol needed to execute a kernel: what the kernel image provides, what has to be prepared in GPU memory, how the QMD hands these to the hardware, and how launch and completion are determined. Section~\ref{sec:7} presents Mini Runtime, which is used to validate these rules: its structure, interfaces and main implementation points, and experimental results on real GPUs. Section~\ref{sec:8} discusses limitations, future work and related work, and Section~\ref{sec:9} concludes.

\section{Background and the Boundary of Public Knowledge}\label{sec:2}

\subsection{From the CUDA API to the GPU Engines}\label{sec:2-1}

We follow the official CUDA names: cudart is the Runtime API library and libcuda is the Driver API library. Both are closed-source user-mode components; we refer to them together as the ``CUDA Runtime'' and do not distinguish them unless stated explicitly. To avoid ambiguity, we never use the bare word ``driver'' for any component: the kernel-mode component is always called the kernel driver (nvidia.ko, KMD for short) or RM.

A complete CUDA call crosses roughly four layers: cudart.so, libcuda.so, nvidia.ko/RM and the GPU hardware. cudart provides the user-visible API semantics and policies; libcuda manages contexts, memory and submission resources; RM manages protected objects, address spaces and scheduling state; on the GPU side, PBDMA and the GPU Front-End fetch the queue and the method stream and dispatch the methods to the Compute Engine or the Copy Engine.

A CUDA stream is a software abstraction at the API level that guarantees FIFO execution. Underneath it is carried by a channel, a command queue implemented jointly by the hardware and the kernel driver.

A CUDA pointer is an address in terms of the API, but in the implementation of cudart/libcuda the underlying memory object may additionally have its own RM handle, CPU mapping and GPU VA.

\subsection{RM ioctls and the Object Model}\label{sec:2-2}

NVIDIA RM carries a large amount of object semantics in a small number of ioctl envelopes. The main interfaces used in this paper are listed below.

\begingroup\small
\begin{xltabular}{\linewidth}{@{}>{\hsize=0.90\hsize\raggedright\arraybackslash}X>{\hsize=1.13\hsize\raggedright\arraybackslash}X>{\hsize=0.97\hsize\raggedright\arraybackslash}X@{}}
\toprule
\textbf{Interface} & \textbf{Key parameters} & \textbf{Public semantics} \\
\midrule
\endhead
\bottomrule
\endfoot
\code{NV\_\allowbreak{}ESC\_\allowbreak{}RM\_\allowbreak{}ALLOC} & parent, new handle, class, class params & Create an object in a parent scope \\
\code{NV\_\allowbreak{}ESC\_\allowbreak{}RM\_\allowbreak{}CONTROL} & target object, command, params & Query or change object state \\
memory allocation / heap control & memory class, size, flags & Create backing memory or a VA range \\
\code{NV\_\allowbreak{}ESC\_\allowbreak{}RM\_\allowbreak{}MAP\_\allowbreak{}MEMORY} & memory object, offset, length & Request a CPU user-space mapping \\
\code{NV\_\allowbreak{}ESC\_\allowbreak{}RM\_\allowbreak{}MAP\_\allowbreak{}MEMORY\_\allowbreak{}DMA} & VA space, memory object, offset & Map a memory object into a GPU VA space \\
\code{NV\_\allowbreak{}ESC\_\allowbreak{}RM\_\allowbreak{}FREE} & object handle & Free an object \\
\end{xltabular}
\endgroup

\code{RM\_\allowbreak{}ALLOC} and \code{RM\_\allowbreak{}CONTROL} are only envelopes; their real meaning depends on the object class, the parent handle, the command id and the parameter layout. In an experiment that observes ioctls, printing the ioctl request number is therefore not enough to recover the relations between objects: the parameters have to be decoded, and the new handle, the output addresses and the status have to be saved after the call returns.

\subsection{Carriers of a Submission: GPFIFO, Pushbuffer, USERD and Doorbell}\label{sec:2-3}

A submission involves four components: the GPFIFO, the pushbuffer, USERD and the doorbell. Their formats are defined by NVIDIA's hardware reference manuals and class headers~\cite{nv-open-gpu-doc,nv-open-gpu-kernel-modules}, and earlier work has described this submission path from the angle of scheduling and performance analysis~\cite{bakita2024demystifying,yan2026revealing,blueprint2025}.

The GPFIFO is a ring of fixed-size entries. An entry does not hold a complete command; it describes the GPU virtual address, the length and control fields of one PB segment. Its format is given in dev\_\allowbreak{}pbdma.ref.txt~\cite{nv-open-gpu-doc}.

The pushbuffer is a method stream made of 32-bit words. PBDMA fetches GPFIFO entries, the Host Front-End parses the PB headers, and the engine object interprets the corresponding methods. The encoding of the PB header is given in dev\_\allowbreak{}ram.ref.txt~\cite{nv-open-gpu-doc}, and the methods are defined in the class header of each engine~\cite{nv-open-gpu-kernel-modules}.

USERD is the shared control area of a channel and holds the progress of the producer and of the consumer. GPPut publishes the ring tail that the producer has prepared; GPGet reflects how far the GPU has consumed. Its layout is given by the class header of the channel~\cite{nv-open-gpu-kernel-modules}.

The usermode doorbell is a different kind of mapping: the CPU writes a work submit token at a specific offset to notify the hardware that a channel has new work. The offset is defined in the header of the usermode class~\cite{nv-open-gpu-kernel-modules}. The public class headers give fields and offsets, but they do not state how an actual mmap, a token and a channel handle correspond.

\subsection{What the Official Material Can and Cannot Answer}\label{sec:2-4}

We use three kinds of official sources.

\begin{enumerate}
  \item open-gpu-kernel-modules~\cite{nv-open-gpu-kernel-modules}: RM objects, control commands, channel allocation parameters and the Ampere class headers.
  \item dev\_\allowbreak{}pbdma.ref.txt~\cite{nv-open-gpu-doc}: the GET, LENGTH and control-entry formats of a GPFIFO entry.
  \item dev\_\allowbreak{}ram.ref.txt~\cite{nv-open-gpu-doc}: fields of a PB entry such as SEC\_\allowbreak{}OP, COUNT, SUBCH and METHOD\_\allowbreak{}ADDRESS.
\end{enumerate}

This material answers ``how is a field encoded'', but on its own it cannot answer ``which objects are needed to build a channel, and in what order'', ``which CPU mapping corresponds to a given GPU VA'' or ``which PB segment does a given doorbell write correspond to''. Answering these requires combining the definitions with the call relations at run time, which is the role of the method in Section~\ref{sec:3}.

\section{Method of Analysis}\label{sec:3}

\subsection{Workload and Observation Principles}\label{sec:3-1}

Because cudart and libcuda are black boxes and nvidia.ko only provides a set of basic primitives, we need a way to observe how libcuda actually uses the KMD.

The most direct way is to intercept ioctl calls and see which basic operations of the KMD libcuda invokes. We also intercept the calls to the cu functions. Analysing the entry parameters of a cu function together with the entry parameters of the ioctls and the call log makes it possible to infer how the cu function is actually implemented.

ioctl is not the only interface between the CUDA Runtime and the KMD. Another important means of interaction is shared memory such as USERD: the GPU can access this memory, and it is also mapped into the virtual address space of the process with mmap, so the host and the GPU can access the same memory at the same time. This is why mmap calls have to be intercepted as well.

Once the mmap calls are known, the encoding of GPU commands and the exact contents of the doorbell can be analysed. The reason is that the CUDA Runtime uses a user-mode command queue: it interacts with the GPU hardware by reading and writing user-mode virtual memory, and the pushbuffer itself is in host memory. Obtaining the addresses of this memory by intercepting mmap is enough to see the contents of the GPFIFO and the pushbuffer.

The range covered by mmap interception is large, however. The observed range can first be narrowed with mprotect, and a state machine driven by the types of the ioctl operations then locates the addresses of the GPFIFO and the pushbuffer more precisely. Further analysis finally determines how the commands in the pushbuffer are encoded, for example how semaphore and DMA commands are encoded.

The experiments use a small CUDA add kernel as the application. It is enough to trigger device initialization, memory preparation, channel construction and a semaphore submission, and it is easy to repeat, compare and trim.

\subsection{Intercepting ioctl: What libcuda Asks of the KMD}\label{sec:3-2}

The first step mentioned in Section~\ref{sec:3-1} is to intercept ioctls between cudart/libcuda and nvidia.ko. This is done by a user-mode sniffer, \code{librm\_\allowbreak{}ioctl\_\allowbreak{}sniff.so}. Through \code{LD\_\allowbreak{}PRELOAD} it overrides libc entry points such as \code{open}, \code{openat}, \code{close}, \code{ioctl}, \code{mmap} and \code{munmap}, registers every fd whose path starts with \code{/\allowbreak{}dev/\allowbreak{}nvidia}, and afterwards handles only the calls on these fds. When libcuda is loaded with \code{RTLD\_\allowbreak{}DEEPBIND}, its bindings to libc symbols are not overridden by \code{LD\_\allowbreak{}PRELOAD}; the tool therefore also offers an \code{LD\_\allowbreak{}AUDIT} mode, which redirects libcuda's bindings to these libc entry points to the same sniffer at dynamic-link time.

RM carries all operations in a few ioctl envelopes (\code{NV\_\allowbreak{}ESC\_\allowbreak{}RM\_\allowbreak{}ALLOC}, \code{NV\_\allowbreak{}ESC\_\allowbreak{}RM\_\allowbreak{}CONTROL}, \code{NV\_\allowbreak{}ESC\_\allowbreak{}RM\_\allowbreak{}MAP\_\allowbreak{}MEMORY}, \code{NV\_\allowbreak{}ESC\_\allowbreak{}RM\_\allowbreak{}MAP\_\allowbreak{}MEMORY\_\allowbreak{}DMA} and \code{NV\_\allowbreak{}ESC\_\allowbreak{}RM\_\allowbreak{}FREE}); what is actually done is decided by the parameters. The wrapper therefore does not record only the request number. Before entering the kernel it saves the input parameters (parent handle, class, control command and parameter structure), and after the call returns it records the status and the outputs (new handle, GPU VA, token and so on). For outer transport commands such as \code{NV\_\allowbreak{}ESC\_\allowbreak{}IOCTL\_\allowbreak{}XFER\_\allowbreak{}CMD}, the payload is unpacked first and then handled as the inner RM escape, so that the outer wrapping is not mistaken for an independent operation. One log record can thus answer: under which parent object libcuda created an object of which class, and which handle it obtained.

The ioctl stream alone lacks the context of ``which cu function is being implemented''. The tool therefore also records the entry to and return from CUDA API calls, so that each cu call forms a window in the log, and the ioctls that occur inside the window are attributed to that API. For example, the window of \code{cuInit} contains fd registration, client creation, various capability queries and, for every device, the creation of device/subdevice, the usermode mapping and the VA space, whereas GPU memory allocation and the creation of the TSG and the channels appear in the window in which the primary context is first activated. The conclusion about the boundary of \code{cuInit} in Section~\ref{sec:4-4} comes from this partitioning. Comparing the arguments of a cu function (such as the size of \code{cuMemAlloc}, or src/dst/bytes of \code{cuMemcpy}) with the parameters of the ioctls in its window then confirms which RM objects and memory an API actually uses.

\subsection{Intercepting mmap: Relating CPU Addresses to RM Objects}\label{sec:3-3}

As Section~\ref{sec:3-1} points out, the second channel between libcuda and the GPU is memory mapped into user space: the GPFIFO, the pushbuffer, USERD, the completion memory and the doorbell are all mapped into user space with mmap and then read and written directly by the CPU. The sniffer therefore intercepts mmap and munmap as well.

The return value of mmap is only a CPU address, though, and carries no identity of its own. The identity comes from the ioctl that precedes it: an RM CPU mapping takes two steps. \code{NV\_\allowbreak{}ESC\_\allowbreak{}RM\_\allowbreak{}MAP\_\allowbreak{}MEMORY} first asks RM for a mapping of a memory handle, and the Linux mmap call then performs the actual mapping. The tool records the first step as a pending map (saving the memory handle, the size and the flags). When the mmap on an NVIDIA fd returns, the second step is paired with it and consumes it immediately, which binds this CPU range to the memory handle. The current implementation keeps only one pending entry. It relies on the assumption that \code{RM\_\allowbreak{}MAP\_\allowbreak{}MEMORY} and the corresponding mmap happen next to each other, with no other NVIDIA mapping in between; the tool does not enforce this assumption, and interleaved mappings from multiple threads may be paired wrongly. A queue matched by thread, fd and request parameters would be more robust and is left as a future improvement.

The GPU address on the other side comes from \code{NV\_\allowbreak{}ESC\_\allowbreak{}RM\_\allowbreak{}MAP\_\allowbreak{}MEMORY\_\allowbreak{}DMA}: it places the same memory handle into a VA space and outputs a GPU VA. One piece of backing memory thus obtains three identities in the log (RM handle, CPU VA and GPU VA), connected by the handle. On this basis the tool maintains two interval maps: CPU range to handle, and GPU range to handle. Given the PB GPU VA in a GPFIFO entry, the tool first finds the covering range in the GPU table, which yields the handle and the displacement from the start of that mapping; it then finds the mapping of the same handle in the CPU table and adds the same displacement to the start of the CPU mapping, which yields a readable CPU pointer. This conversion assumes that the mappings on both sides start at the same offset of the object.

\subsection{An ioctl State Machine: Narrowing the Memory to Observe}\label{sec:3-4}

Section~\ref{sec:3-1} notes that the range covered by mmap is large and that a state machine driven by the types of the ioctl operations is needed to narrow the observation down to the GPFIFO and the pushbuffer. The reason is that a CUDA process produces a large number of NVIDIA-related mmaps, most of which have nothing to do with the submission path. Scanning by content patterns (for example, looking for words that resemble a PB header) is unreliable, and it cannot tell which channel a piece of memory belongs to.

The state machine is advanced only by calls that return successfully, and maintains the state listed in the table below. \code{RM\_\allowbreak{}ALLOC} creates objects, memory allocation creates backing stores, \code{RM\_\allowbreak{}MAP\_\allowbreak{}MEMORY\_\allowbreak{}DMA} adds GPU VA intervals, \code{RM\_\allowbreak{}MAP\_\allowbreak{}MEMORY} creates the pending state, and the return value of the following mmap completes the CPU interval.

\begingroup\small
\begin{xltabular}{\linewidth}{@{}>{\hsize=0.79\hsize\raggedright\arraybackslash}X>{\hsize=0.83\hsize\raggedright\arraybackslash}X>{\hsize=1.38\hsize\raggedright\arraybackslash}X@{}}
\toprule
\textbf{State} & \textbf{Key} & \textbf{Contents} \\
\midrule
\endhead
\bottomrule
\endfoot
fd table & fd & device node, ctl/device role and lifetime \\
object table & client + handle & class, parent, creation parameters and lifetime \\
memory table & memory handle & size, flags, CPU/GPU mappings \\
pending map & most recent \code{RM\_\allowbreak{}MAP\_\allowbreak{}MEMORY} & handle, size and flags awaiting the next mmap on an NVIDIA fd (single slot, see \S\ref{sec:3-3}) \\
CPU region table & CPU address interval & memory handle, object offset and region kind \\
GPU VA interval map & GPU VA interval & memory handle, object offset and CPU mirror \\
channel table & channel handle & GPFIFO, USERD, capacity, token, last GPPut \\
\end{xltabular}
\endgroup

With this state, the identity of every key region on the submission path is obtained directly from ioctl parameters, without guessing.

\begin{itemize}
  \item GPFIFO and USERD: the parameters of channel allocation give the location of the GPFIFO and \code{gpFifoEntries}, as well as \code{hUserdMemory} and \code{userdOffset}. The corresponding memory already has CPU/GPU mappings in the memory table, from which the channel table records the address and the capacity of the ring.
  \item Doorbell: the usermode object is created with the subdevice as its parent, and its mapping is the doorbell MMIO page. The token output by \code{GPFIFO\_\allowbreak{}GET\_\allowbreak{}WORK\_\allowbreak{}SUBMIT\_\allowbreak{}TOKEN} is recorded in the corresponding channel.
  \item Pushbuffer: it is not identified from mmap directly. After a GPFIFO entry appears, the GET field of the entry (a GPU VA) is looked up in the GPU VA interval map to obtain the handle, and the CPU region table then gives a readable address.
  \item Completion memory: confirmed afterwards from the fact that the GPU writes to and the CPU polls the same backing memory.
\end{itemize}

After this step, the memory to be observed shrinks from ``all NVIDIA mmaps'' to a few definite regions per channel: the GPFIFO ring, USERD, the usermode doorbell page and the PB ranges referenced by the GPFIFO.

\subsection{Capturing Submissions with mprotect: the Doorbell as the Boundary}\label{sec:3-5}

Knowing the addresses is not enough; we also need to know when the CPU writes to them. After a channel has been built, no command submission goes through ioctl, and the only signal that ``a submission has happened'' is the doorbell write. The tool write-protects the usermode doorbell page with \code{mprotect} (enabled by \code{RM\_\allowbreak{}SNIFF\_\allowbreak{}TRAP\_\allowbreak{}DOORBELL=1}): a write by the CPU raises a protection fault, the handler records the write, temporarily lifts the protection, single-steps the instruction and then restores the protection. Page protection slows execution down, so it is used only to determine where each submission happens and what it contains, never for timing.

The handler decodes the 32-bit value being written from the faulting instruction. If it equals the work submit token already obtained for some channel, the tool reads only USERD.GPPut of that channel. If decoding fails or no channel matches, the tool falls back to checking whether GPPut has advanced on any registered channel, and marks such boundaries with a different reason in the log. In both cases the entries are determined only from the GPPut increment; the PB is never guessed from memory contents.

\subsection{Analysing the PB Encoding: from Raw Words to Command Semantics}\label{sec:3-6}

The last step of Section~\ref{sec:3-1} is to analyse the captured raw segments and determine how commands such as semaphore and DMA are encoded. Capture and analysis are two separate steps: the first only outputs raw segments whose addresses are fully accounted for, and an error in the analysis does not change the capture boundaries.

The analysis relies on two levels of state. The first is the PB header defined in dev\_\allowbreak{}ram.ref.txt: SEC\_\allowbreak{}OP, COUNT, SUBCH and METHOD\_\allowbreak{}ADDRESS determine how the following words are consumed. The data after an incrementing header apply to successive methods, while a non-incrementing header writes several data words to the same method. The second is the class currently bound to a subchannel: only after \code{SET\_\allowbreak{}OBJECT(class\_\allowbreak{}id)} has appeared in the PB are method offsets on that subchannel looked up in the corresponding class header. The analysis does not assume that ``subchannel 1 is always compute'', and when the starting point, COUNT or the binding is missing it does not force a resynchronization across unknown data. Method names and meanings are taken only from the public class headers.

On this basis, comparing the PB captured in the window of a cu call word by word with the public class headers confirms, for example, the arrangement of the five data words \code{SEM\_\allowbreak{}ADDR\_\allowbreak{}LO/\allowbreak{}HI}, payload and \code{SEM\_\allowbreak{}EXECUTE} in a semaphore release packet, and that in Inline DMA \code{LOAD\_\allowbreak{}INLINE\_\allowbreak{}DATA} uses a non-incrementing header, COUNT is the number of data words rather than bytes, and the method address is the byte offset from the class header shifted right by two bits.

\section{Runtime Foundations: Initialization, Objects and Memory}\label{sec:4}

This section and Sections~\ref{sec:5} and~\ref{sec:6} present the mechanism model of this paper. Its conclusions are obtained by the method of Section~\ref{sec:3} combined with the public definitions, and are tested by the independent implementation and experiments of Section~\ref{sec:7}. This section deals with the foundations that must exist before any submission: what RM is, what USERD is, the two stages of initialization, the dependencies between RM objects, and how one piece of memory obtains the three identities of RM handle, CPU VA and GPU VA at the same time. Section~\ref{sec:5} builds on these foundations and describes how a channel is constructed and used for submission.

\subsection{The Resource Manager}\label{sec:4-1}

The Resource Manager (RM) is the module in nvidia.ko that manages GPU resources; its source and its ioctl interface are public~\cite{nv-open-gpu-kernel-modules}. It offers user space an object model: GPU devices, address spaces, memory, TSGs, channels and engines are all RM objects~\cite{bakita2024demystifying}. Each has a type number (class) and a 32-bit handle that is chosen by user space and unique within a client. Objects form a parent/child tree rooted at the client, and freeing an object frees its children with it. User space operates on these objects through a few ioctls (Section~\ref{sec:2-2}): \code{RM\_\allowbreak{}ALLOC} creates an object, \code{RM\_\allowbreak{}CONTROL} executes a command or a query, \code{RM\_\allowbreak{}MAP\_\allowbreak{}MEMORY} and \code{RM\_\allowbreak{}MAP\_\allowbreak{}MEMORY\_\allowbreak{}DMA} map memory into the CPU and the GPU address space respectively, and \code{RM\_\allowbreak{}FREE} frees an object. What exactly is done is decided by the class, the command number and the parameter structure in the arguments.

\subsection{USERD}\label{sec:4-2}

USERD is a control area with a fixed format, one per channel; its layout is given in the hardware documentation~\cite{nv-open-gpu-doc} and in the class header of the channel~\cite{nv-open-gpu-kernel-modules}. This paper uses two of its fields: \code{GP\_\allowbreak{}PUT} is written by the CPU and marks the tail of the published entries in the GPFIFO; \code{GP\_\allowbreak{}GET} is written by the GPU and marks the position up to which PBDMA has consumed. The Ampere layout (\code{clc56f.h}) has both. The public Blackwell layout (\code{clca6f.h}) defines only \code{GP\_\allowbreak{}PUT}; the consequences are discussed in Sections~\ref{sec:5-3} and~\ref{sec:7-4}.

\subsection{The Complete Path from a CUDA Call to a GPU Result}\label{sec:4-3}

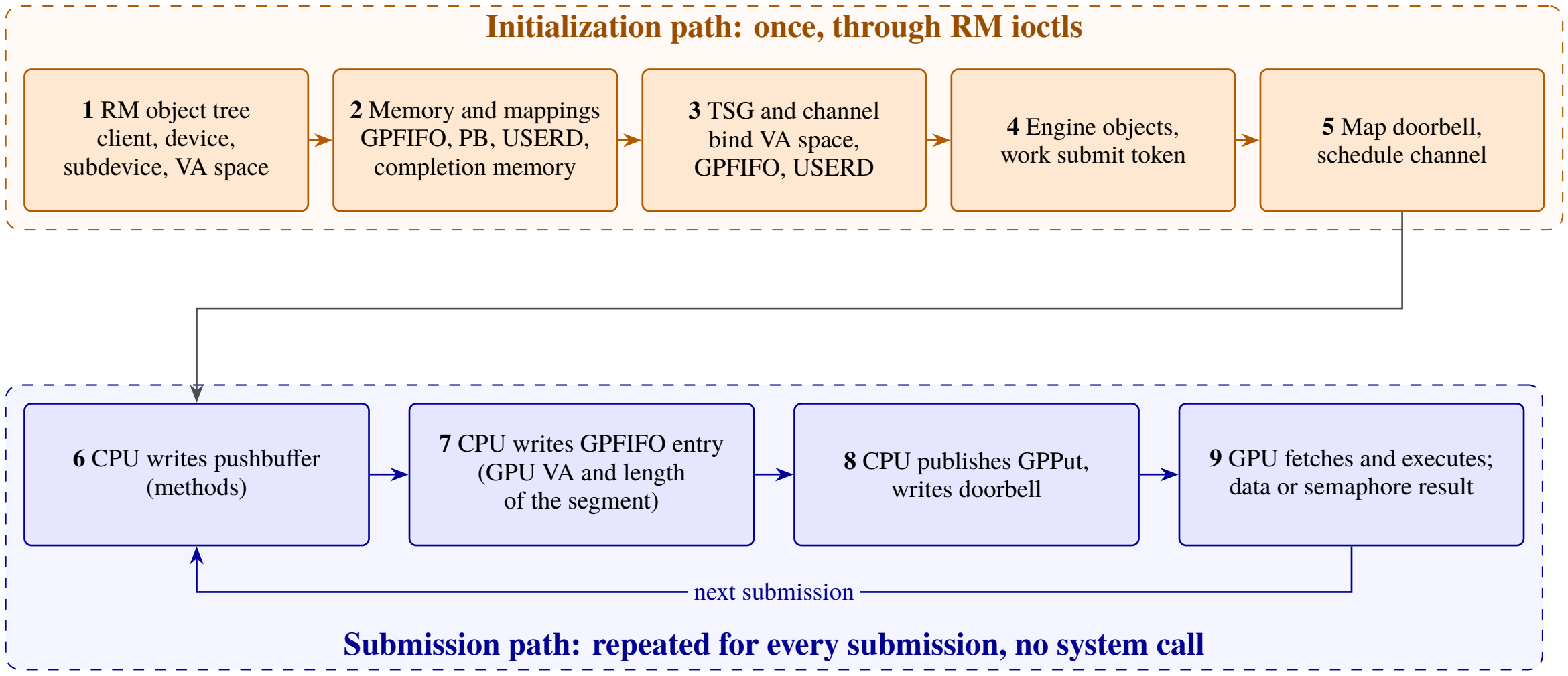
\begin{figure}[htbp]
  \centering
\begin{tikzpicture}[
    font=\scriptsize, >={Stealth[length=1.8mm]}, line width=0.5pt,
    stp/.style={rounded corners=2pt, align=center, inner sep=2.5pt,
                 minimum height=14mm},
    ini/.style={stp, draw=orange!70!black, fill=orange!18, minimum width=28mm},
    sbm/.style={stp, draw=blue!60!black, fill=blue!10, minimum width=34mm},
    grp/.style={dashed, rounded corners=4pt, inner sep=5pt},
    ttl/.style={font=\footnotesize\bfseries, inner sep=1pt},
  ]
  \node[ini] (S1) at (1.40, 0)  {\textbf{1} RM object tree\\client, device,\\subdevice, VA space};
  \node[ini] (S2) at (4.45, 0)  {\textbf{2} Memory and mappings\\GPFIFO, PB, USERD,\\completion memory};
  \node[ini] (S3) at (7.50, 0)  {\textbf{3} TSG and channel\\bind VA space,\\GPFIFO, USERD};
  \node[ini] (S4) at (10.55, 0) {\textbf{4} Engine objects,\\work submit token};
  \node[ini] (S5) at (13.60, 0) {\textbf{5} Map doorbell,\\schedule channel};
  \foreach \a/\b in {S1/S2, S2/S3, S3/S4, S4/S5}
    \draw[->, orange!70!black] (\a) -- (\b);
  \coordinate (T1) at (7.5, 1.15);
  \begin{scope}[on background layer]
    \node[grp, draw=orange!70!black, fill=orange!4, fit=(S1)(S5)(T1)] (G1) {};
  \end{scope}
  \node[ttl, text=orange!60!black] at (7.5, 1.1)
    {Initialization path: once, through RM ioctls};

  \node[sbm] (S6) at (1.70, -3.3)  {\textbf{6} CPU writes pushbuffer\\(methods)};
  \node[sbm] (S7) at (5.50, -3.3)  {\textbf{7} CPU writes GPFIFO entry\\(GPU VA and length\\of the segment)};
  \node[sbm] (S8) at (9.30, -3.3)  {\textbf{8} CPU publishes GPPut,\\writes doorbell};
  \node[sbm] (S9) at (13.10, -3.3) {\textbf{9} GPU fetches and executes;\\data or semaphore result};
  \foreach \a/\b in {S6/S7, S7/S8, S8/S9}
    \draw[->, blue!60!black] (\a) -- (\b);
  \draw[->, blue!60!black] (S9.south) -- ++(0, -0.45) -| (S6.south);
  \node[font=\scriptsize, text=blue!55!black, fill=blue!4, inner sep=1.5pt] at (7.4, -4.45)
    {next submission};
  \coordinate (T2) at (7.4, -5.05);
  \begin{scope}[on background layer]
    \node[grp, draw=blue!60!black, fill=blue!4, fit=(S6)(S9)(T2)] (G2) {};
  \end{scope}
  \node[ttl, text=blue!55!black] at (7.4, -5.0)
    {Submission path: repeated for every submission, no system call};

  \draw[->, black!70] (S5.south) -- ++(0, -0.95) -| (S6.north);
\end{tikzpicture}
  \caption{The nine steps from initialization to an executed command. Steps 1--5 (orange) form the initialization path: they go through RM ioctls and run once. Steps 6--9 (blue) form the submission path: they repeat for every submission and involve no system call.}\label{fig:path}
\end{figure}

Initialization creates RM objects through ioctls, sets up the memory mappings on the CPU and the GPU side, and prepares the GPFIFO, the pushbuffer, USERD and the doorbell for the channel. Every later submission reuses these resources directly: it only writes a new PB segment, advances the GPFIFO tail and writes the doorbell once to notify the GPU, without entering the kernel again. Taken together, a complete command submission goes through the following nine steps (Figure~\ref{fig:path}).

\begin{enumerate}
  \item Create the RM object hierarchy: client $\rightarrow$ device/subdevice $\rightarrow$ VA space, which provides the scope and the GPU address space for later objects.
  \item Allocate shared memory and map it on both sides: the GPFIFO, the pushbuffer, USERD and the completion memory each obtain a GPU VA and a CPU VA.
  \item Create the TSG and the channel: this binds the address space, the GPFIFO and USERD to one command queue.
  \item Create the engine objects and obtain the work submit token: this fixes which kind of engine executes the commands and yields the token that identifies the channel.
  \item Map the doorbell page and schedule the channel: only from this point on does PBDMA serve the channel.
  \item The CPU writes the pushbuffer: commands are written into a pushbuffer segment.
  \item The CPU writes a GPFIFO entry: an entry pointing to this pushbuffer segment is written at the ring tail.
  \item The CPU publishes GPPut and writes the doorbell: this announces the new entry and tells the hardware to check the channel.
  \item The GPU fetches and executes: PBDMA fetches the entry and the commands, the engine executes them, and the target data changes or a semaphore is written.
\end{enumerate}

Steps 1 to 5 are the initialization path (orange in the figure) and run once; steps 6 to 9 are the submission path (blue) and are repeated for every submission. The order of the first five steps is one feasible order: as long as the dependencies of Section~\ref{sec:4-5} are satisfied, they can be divided differently.

\subsection{Two Stages of Initialization: Device Level and Context Level}\label{sec:4-4}

CUDA initialization can further be divided into two stages, device-level initialization and primary context initialization. They are mostly triggered at the same moment, and channel initialization is part of context initialization.

\subsubsection{Device-Level Initialization}\label{sec:4-4-1}

The first stage sets up process-level and device-level state. The steps are listed in dependency order.

\begin{enumerate}
  \item Open \code{/\allowbreak{}dev/\allowbreak{}nvidiactl}, register the control fd and check the driver version.
  \item Create the process-level RM client, which forms the handle namespace of the process; all later RM objects are created under this client.
  \item Open \code{/\allowbreak{}dev/\allowbreak{}nvidia-uvm} and initialize UVM (when UVM is enabled).
  \item Enumerate the visible GPUs and perform device-level initialization for each of them:
\begin{itemize}
  \item open \code{/\allowbreak{}dev/\allowbreak{}nvidiaN} and register the device fd, create the device under the client and the subdevice under the device;
  \item query the device identity, the supported object classes and the capabilities on the device, which decides the classes later used for the TSG, the channels and the engines;
  \item create the usermode object with the subdevice as its parent and mmap it, which yields the doorbell page;
  \item create the VA space with the device as its parent and register the GPU with UVM.
\end{itemize}
\end{enumerate}

When \code{cuInit} returns, the process owns the RM client and, for every GPU, the device/subdevice, the VA space and the doorbell page. In other words it knows which GPUs it can access, what capabilities they have, and where their address spaces and notification entry points are. It does not yet have any TSG, channel or engine object, and it has not allocated any GPU memory.

The doorbell page and the VA space are device-level state, which matches the range over which they are shared:

\begin{itemize}
  \item there is one doorbell page per device, and all channels write their tokens to the same address (step 5 in Section~\ref{sec:5-2}); it belongs to the device, not to a context;
  \item the VA space is created once per device, and every TSG created afterwards references it.
\end{itemize}

\subsubsection{Primary Context Initialization}\label{sec:4-4-2}

The second stage sets up the state of the submission channel. It continues from the device-level state left by the first stage; the steps are again listed in dependency order.

\begin{enumerate}
  \item Register the VA space of the device with UVM.
  \item Allocate the GPFIFO, USERD, the PB and the completion memory under the device, and map them on the CPU and the GPU side (Section~\ref{sec:4-6}).
  \item Create the TSG, whose parameters reference the VA space created by \code{cuInit}; then create the context share under the TSG.
  \item Create the channel under the TSG, whose parameters reference the GPFIFO and USERD of step 2; then create the compute and copy engine objects under the channel.
  \item Obtain the work submit token and schedule the channel.
\end{enumerate}

Only at this point is the channel ready for submission. PB writes, GPFIFO entries, GPPut and doorbell writes appear only when an operation is actually submitted.

\code{cuInit} is therefore equivalent neither to context creation nor to channel submission: it only prepares the device to the point where a channel can be built, not to the point where work can be submitted. For the Runtime API, the first \code{cudaSetDevice} may (depending on the CUDA version) also trigger the activation of the primary context, so a performance experiment should first call \code{cudaSetDevice(0)} to complete this stage and only then measure steady-state operations.

Note that this staged implementation is a software policy of libcuda, not a mechanism imposed by the hardware or by RM. The Mini Runtime of Section~\ref{sec:7} divides the work differently: its mechanism layer completes all steps in one initialization, while its Driver API entry points defer the VA space and the doorbell mapping to \code{cuCtxCreate} (Section~\ref{sec:7-2}). The only thing that cannot change is the dependency order between the objects (end of Section~\ref{sec:4-5}). The RM object graph below describes how context activation continues on top of the process-level and device-level state built by \code{cuInit}.

\subsection{The Initialization Call Chain and the RM Object Graph}\label{sec:4-5}

\begin{figure}[H]
  \centering
\begin{tikzpicture}[
    font=\footnotesize, >={Stealth[length=1.8mm]}, line width=0.5pt,
    obj/.style={draw=black!65, rounded corners=2pt, align=center, inner sep=3pt,
                minimum height=10mm, minimum width=26mm},
    dev/.style={obj, fill=yellow!18},
    ctx/.style={obj, fill=green!12},
    refa/.style={->, dashed, draw=red!55!black},
    lbl/.style={font=\scriptsize, inner sep=1.5pt, align=center},
    rlbl/.style={lbl, text=red!50!black},
  ]
  \node[dev] (CL)  at (7.5, 0)     {\textbf{Client}\\{\scriptsize handle namespace of the process}};
  \node[dev] (DV)  at (7.5, -1.5)  {\textbf{Device}\\{\scriptsize scope of one GPU}};

  \node[dev] (SD)  at (1.5, -3.4)  {\textbf{Subdevice}\\{\scriptsize device control}};
  \node[ctx, minimum width=36mm] (MEM) at (5.3, -3.4)
    {\textbf{Memory objects}\\{\scriptsize GPFIFO, USERD, pushbuffer, completion}};
  \node[dev] (VA)  at (9.5, -3.4)  {\textbf{VA space}\\{\scriptsize GPU virtual addresses}};
  \node[ctx] (TSG) at (13.3, -3.4) {\textbf{TSG}\\{\scriptsize scheduling container}};

  \node[dev] (UM)  at (1.5, -5.4)  {\textbf{Usermode object}\\{\scriptsize mmap gives the doorbell}};
  \node[ctx, dashed] (CS) at (10.2, -5.4) {\textbf{Context share}\\{\scriptsize optional; RM adds a default}};
  \node[ctx] (CH)  at (13.3, -5.4) {\textbf{Channel}\\{\scriptsize GPFIFO submission context}};
  \node[ctx] (EN)  at (13.3, -7.3) {\textbf{Engine objects}\\{\scriptsize compute, copy}};

  \draw[->] (CL) -- (DV);
  \coordinate (BUS) at (7.5, -2.45);
  \draw (DV.south) -- (BUS);
  \draw (SD |- BUS) -- (TSG |- BUS);
  \foreach \n in {SD, MEM, VA, TSG}
    \draw[->] (\n |- BUS) -- (\n.north);
  \draw[->] (SD) -- (UM);
  \draw[->] (TSG) -- (CH);
  \draw[->] (TSG.south west) -- (CS.north east);
  \draw[->] (CH) -- (EN);

  \draw[refa] (TSG.west) -- node[rlbl, above] {hVASpace} (VA.east);
  \draw[refa] (MEM.east) -- node[rlbl, above] {mapped} node[rlbl, below] {into} (VA.west);
  \draw[refa] ($(CH.south west)+(0.35, 0)$) -- ++(0, -0.75) -| (MEM.south);
  \node[rlbl, fill=white] at (8.0, -6.6)
    {hUserdMemory (handle of USERD), gpFifoOffset (GPU VA of the GPFIFO)};

  \draw[->] (0.2, 0.25) -- (1.1, 0.25) node[lbl, right] {parent / child};
  \draw[refa] (0.2, -0.2) -- (1.1, -0.2) node[rlbl, right] {reference in creation parameters};
  \node[dev, minimum width=5mm, minimum height=3mm] at (0.65, -0.7) {};
  \node[lbl, right] at (1.1, -0.7) {device-level stage (\S\ref{sec:4-4})};
  \node[ctx, minimum width=5mm, minimum height=3mm] at (0.65, -1.15) {};
  \node[lbl, right] at (1.1, -1.15) {context-level stage (\S\ref{sec:4-4})};
\end{tikzpicture}
  \caption{The RM object graph after initialization. Solid arrows are parent/child relations; dashed arrows are references made through creation parameters or mappings. Colors mark the two initialization stages of \S\ref{sec:4-4}. Auxiliary query objects are omitted.}\label{fig:2}
\end{figure}
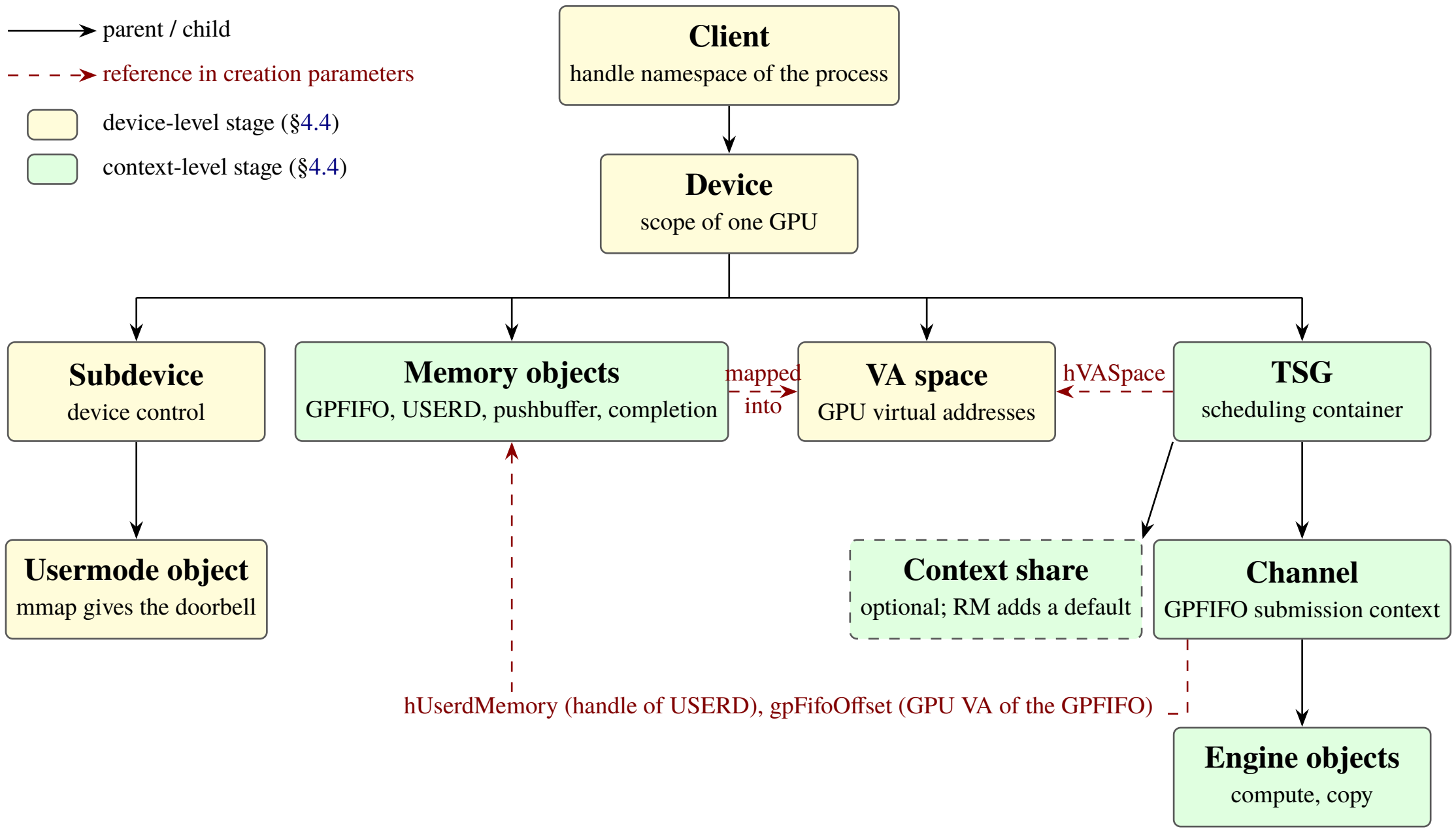

Which objects exist in RM after initialization, and how they are related, determines which resources later submissions can use. Every successful \code{RM\_\allowbreak{}ALLOC} gives a parent handle, a new handle and a class; linking these calls by parent yields the object graph of Figure~\ref{fig:2}. The table below describes the objects in the figure one by one.

\begingroup\small
\begin{xltabular}{\linewidth}{@{}ll>{\hsize=1.00\hsize\raggedright\arraybackslash}X@{}}
\toprule
\textbf{Object} & \textbf{Typical parent} & \textbf{Role in submission} \\
\midrule
\endhead
\bottomrule
\endfoot
root client & none & process-level RM handle namespace \\
device & client & device scope of the target GPU \\
subdevice & device & device control; parent of the usermode object \\
VA space & device & GPU virtual address namespace used by channels; device-level and shared across contexts; referenced by the TSG (or context share) creation parameters; channels bind to it through the TSG \\
memory object & device & backing of GPFIFO, USERD, pushbuffer and completion memory; referenced by the channel creation parameters \\
TSG & device & scheduling container for channels; its creation parameters reference the VA space \\
context share & TSG & binds the VA space to channels; if not created explicitly, RM creates a default one in the TSG \\
channel GPFIFO & TSG & GPFIFO submission context; its creation parameters give the GPU VA of the GPFIFO and the memory handle of USERD \\
engine object & channel & gives PB methods their compute or copy meaning \\
usermode object & subdevice & provides the doorbell MMIO mapping; device-level, created in \code{cuInit} and shared by all channels \\
\end{xltabular}
\endgroup

The objects in the figure are related in two ways, which serve different purposes.

A parent/child relation is established by the parent argument of \code{RM\_\allowbreak{}ALLOC} and determines ownership and lifetime: freeing a parent frees all objects below it, so freeing the client reclaims all GPU resources of the process. The handle itself is unique within a client (Section~\ref{sec:4-1}), and the object table identifies an object by client plus handle.

A reference relation is established by a handle in the creation parameters: the TSG references the VA space, and the channel references the memory object of USERD and gives the location of the GPFIFO as a GPU VA. The parent of a referenced object is the device, not the object that references it. As a consequence:

\begin{itemize}
  \item one VA space can be referenced by several TSGs;
  \item freeing a TSG or a channel does not free the VA space and the memory they reference;
  \item the address space of a channel cannot be specified directly in its creation parameters; it can only be inherited through the context share under the TSG. The context share can be created explicitly; if it is omitted, RM creates a default one in the TSG, and both ways give the same binding.
\end{itemize}

\subsection{The Three Identities of a Memory Object and the Address Chain}\label{sec:4-6}

A piece of memory used by both the CPU and the GPU has three identities on the submission path. They are produced by different interfaces, handed to different users and valid in different scopes.

\begingroup\small
\begin{xltabular}{\linewidth}{@{}l>{\hsize=1.04\hsize\raggedright\arraybackslash}X>{\hsize=1.20\hsize\raggedright\arraybackslash}X>{\hsize=0.77\hsize\raggedright\arraybackslash}X@{}}
\toprule
\textbf{Identity} & \textbf{Produced by} & \textbf{Used by} & \textbf{Scope} \\
\midrule
\endhead
\bottomrule
\endfoot
RM memory handle & chosen by user space when a memory object is allocated or registered, recorded by RM & later ioctls: mapping, freeing & one client \\
CPU VA & mmap on the device fd after \code{RM\_\allowbreak{}MAP\_\allowbreak{}MEMORY} & CPU: writing commands, GPFIFO entries and GPPut; polling completion & the process address space \\
GPU VA & \code{RM\_\allowbreak{}MAP\_\allowbreak{}MEMORY\_\allowbreak{}DMA} & GPU: PBDMA fetches entries and commands; engines read and write data & the VA space it is mapped into \\
\end{xltabular}
\endgroup

In general the numeric values of the three identities are unrelated; what ties them together is the RM handle. Some memory managed by UVM is an exception.

Take the pushbuffer as an example. Allocating it takes four operations, and the three identities are produced in turn.

\begin{enumerate}
  \item Allocate the backing: \code{RM\_\allowbreak{}ALLOC} with \code{hDevice} as the parent, with parameters giving the size and the GPU memory attributes. From now on the \code{hMemory} chosen by user space stands for this memory.
  \item Map it on the GPU side: \code{RM\_\allowbreak{}MAP\_\allowbreak{}MEMORY\_\allowbreak{}DMA} takes \code{hMemory} and the \code{hVASpace} of the channel. The returned \code{dmaOffset} is the GPU VA, which is later written into the GET field of GPFIFO entries.
  \item Map it on the CPU side: \code{RM\_\allowbreak{}MAP\_\allowbreak{}MEMORY} requests a CPU mapping of \code{hMemory}, and an mmap on the device fd then yields the CPU VA, which the CPU uses to write command words.
  \item Free it: \code{RM\_\allowbreak{}FREE(hMemory)}, after which both mappings become invalid.
\end{enumerate}

A GPU VA is meaningful only relative to a VA space. The two key inputs of \code{RM\_\allowbreak{}MAP\_\allowbreak{}MEMORY\_\allowbreak{}DMA} are the handle of the VA space and the handle of the memory, and the GPU VA it outputs is valid only in this VA space; mapping the same memory into another VA space gives a different GPU VA. A GPU VA in a command is interpreted in the VA space bound to the channel that executes it (Section~\ref{sec:4-5}). Every piece of memory a channel uses (the GPFIFO, the pushbuffer, USERD, the completion memory, and the source and destination of a memcpy) must therefore be mapped into this same VA space (Section~\ref{sec:5-2}).

A VA range, a backing and a GPU VA are three different states.

\begin{itemize}
  \item VA range: an address interval reserved in a VA space, itself an RM object. Reserving an interval does not provide memory.
  \item Backing: the actual memory. Allocating memory does not provide an address.
  \item GPU VA: exists only after \code{RM\_\allowbreak{}MAP\_\allowbreak{}MEMORY\_\allowbreak{}DMA} has placed the backing into the interval. When no fixed address is requested, RM chooses it and returns it in \code{dmaOffset}.
\end{itemize}

The backing can be GPU memory or host memory. A host pointer therefore cannot be used directly as the source address of the Copy Engine; the memory has to be registered and then mapped first (Section~\ref{sec:7-5-2}).

\section{Channel Construction and Command Submission}\label{sec:5}

Section~\ref{sec:4} described two foundations, RM objects and memory addresses. This section turns to another important component, the channel. Section~\ref{sec:5-1} explains what a channel is and what it consists of; Section~\ref{sec:5-2} gives the order in which a channel is constructed and its state afterwards; Section~\ref{sec:5-3} describes the protocol of one command submission, from writing the pushbuffer to writing the doorbell; Section~\ref{sec:5-4} discusses completion notification.

\subsection{Properties and Composition of a Channel}\label{sec:5-1}

A channel is an independent command queue on the GPU with the following properties.

\begin{itemize}
  \item Ordered execution: the commands within one channel are fetched and executed by the GPU in the order of submission; this is achieved by software and hardware together. The FIFO semantics of a CUDA stream mentioned in Section~\ref{sec:2-1} is provided by this property underneath.
  \item Relation to streams: a CUDA stream is carried by a channel underneath. How the two correspond is a policy of the runtime and outside the scope of this paper (Section~\ref{sec:1-2}); the channel itself is not aware of streams.
  \item Independent progress: every channel has its own queue (the GPFIFO) and progress record (USERD); submission and consumption on different channels do not affect each other.
  \item Time-sliced scheduling: channels are time-sliced by the GPU in units of TSGs, and the channels in one TSG share a timeslice.
  \item User-mode submission: once constructed, a channel accepts commands through writes to user-mode memory and the doorbell only, without going through the kernel.
\end{itemize}

In terms of implementation, a channel is not a single object but a combination of three kinds of resources.

\begin{enumerate}
  \item RM objects: software objects registered in RM and identified by handles.
  \item Shared memory: memory accessed by both the CPU and the GPU and used to exchange commands and progress. Internal memory managed by RM and the GPU firmware and invisible to user space is not included.
  \item Hardware components: the parts of the GPU that fetch and execute commands.
\end{enumerate}

The table below lists these components.

\begingroup\small
\begin{xltabular}{\linewidth}{@{}>{\hsize=0.66\hsize\raggedright\arraybackslash}Xl>{\hsize=1.25\hsize\raggedright\arraybackslash}X>{\hsize=1.08\hsize\raggedright\arraybackslash}X@{}}
\toprule
\textbf{Component} & \textbf{Category} & \textbf{Role in the channel} & \textbf{Origin} \\
\midrule
\endhead
\bottomrule
\endfoot
Channel object & RM object & identifies the channel; binds GPFIFO and USERD at creation; inherits the VA Space through the TSG & \code{RM\_\allowbreak{}ALLOC}, parent: TSG \\
TSG & RM object & scheduling unit; channels in a TSG share a timeslice; binds the VA Space at creation & \code{RM\_\allowbreak{}ALLOC}, parent: device; parameters reference \code{hVASpace} \\
VA Space & RM object & defines how every GPU address in commands is interpreted & \code{RM\_\allowbreak{}ALLOC}, parent: device; referenced by the TSG, inherited by the channel \\
Engine object & RM object & lets the channel issue commands to the compute or copy engine & \code{RM\_\allowbreak{}ALLOC}, parent: channel \\
Work submit token & RM control output & identifies the channel in doorbell writes & \code{GPFIFO\_\allowbreak{}GET\_\allowbreak{}WORK\_\allowbreak{}SUBMIT\_\allowbreak{}TOKEN} \\
GPFIFO & shared memory & ring of entries, each pointing to a pushbuffer segment & allocated and mapped on CPU and GPU; located by \code{gpFifoOffset} (its GPU VA) and \code{gpFifoEntries} \\
Pushbuffer (PB) & shared memory & holds the commands to execute & allocated and mapped on CPU and GPU \\
USERD & shared memory & holds GPPut (written by CPU) and, on Ampere, GPGet (written by GPU) & referenced by \code{hUserdMemory}, \code{userdOffset} \\
Completion memory & shared memory & receives semaphore payloads so the CPU can tell when commands complete & allocated and mapped on CPU and GPU \\
Error notifier & shared memory & receives error information from RM when the channel faults & optional; referenced by \code{hObjectError} \\
Doorbell & hardware register & CPU writes the token to make the GPU check the channel & usermode object mapped into user space by mmap \\
PBDMA & hardware unit & reads USERD and GPFIFO, fetches the pushbuffer & built into the GPU; serves a channel only after it is scheduled \\
Front-End & hardware unit & parses commands and dispatches them to engines & built into the GPU \\
Compute / Copy Engine & hardware unit & executes compute and data copies & built into the GPU; selected by the engine object's class, whose number varies by architecture \\
\end{xltabular}
\endgroup

RM objects matter only during construction and release: they record the ownership of resources (handles), fix the address space (VA Space), configure which kind of engine executes the commands (the engine object: Compute Engine or Copy Engine), and assign the channel the token used for notification.

Shared memory is where the CPU and the GPU actually exchange commands and progress: the CPU writes the pushbuffer, the GPFIFO and USERD through CPU VAs, and the GPU reads the same memory through GPU VAs.

The hardware components do the consuming: a doorbell write makes the GPU start checking the corresponding channel, PBDMA fetches the pushbuffer according to USERD and the GPFIFO, and the GPU Front-End dispatches the commands to the engines for execution.

In terms of resources, then, constructing a channel means preparing the RM objects and the shared memory, binding the two as the hardware interface requires, and starting scheduling. After that, the CPU submits commands to the channel just by writing shared memory and triggering the doorbell, and the kernel is no longer involved.

\subsection{Constructing a Channel}\label{sec:5-2}

By dependency, constructing a channel takes six steps. The table below summarizes the RM calls, the key parameters and the result of each step.

\begingroup\small
\begin{xltabular}{\linewidth}{@{}l>{\hsize=0.72\hsize\raggedright\arraybackslash}X>{\hsize=1.10\hsize\raggedright\arraybackslash}X>{\hsize=1.10\hsize\raggedright\arraybackslash}X>{\hsize=1.08\hsize\raggedright\arraybackslash}X@{}}
\toprule
\textbf{\#} & \textbf{Step} & \textbf{RM call and parent} & \textbf{Key parameters} & \textbf{Result} \\
\midrule
\endhead
\bottomrule
\endfoot
1 & Allocate and map memory & memory allocation under the device; \code{RM\_\allowbreak{}MAP\_\allowbreak{}MEMORY\_\allowbreak{}DMA}; \code{RM\_\allowbreak{}MAP\_\allowbreak{}MEMORY} and mmap & size; VA space & GPU VA and CPU VA of GPFIFO, PB, USERD, completion memory and error notifier (\S\ref{sec:4-6}) \\
2 & Create the TSG & \code{RM\_\allowbreak{}ALLOC}, parent: device & \code{hVASpace} & TSG bound to the VA space \\
3 & Create the channel & \code{RM\_\allowbreak{}ALLOC}, parent: TSG & \code{gpFifoOffset}, \code{gpFifoEntries}; \code{hUserdMemory}, \code{userdOffset}; \code{hObjectError} (optional); \code{hVASpace} = 0 & channel bound to its GPFIFO and USERD \\
4 & Create engine objects & \code{RM\_\allowbreak{}ALLOC}, parent: channel & compute class; copy class & channel can issue compute and copy methods \\
5 & Get the token, map the doorbell & \code{GPFIFO\_\allowbreak{}GET\_\allowbreak{}WORK\_\allowbreak{}SUBMIT\_\allowbreak{}TOKEN} on the channel; usermode object under the subdevice, then mmap & none & work submit token; doorbell page \\
6 & Schedule the channel & GPFIFO schedule control on the TSG & enable & PBDMA starts serving the channel \\
\end{xltabular}
\endgroup

Beyond the steps in the table, three points deserve attention.

\begin{itemize}
  \item The address space is inherited through the TSG. \code{hVASpace} of the channel is set to 0; if a VA Space is specified separately on a channel inside a TSG, RM returns \code{NV\_\allowbreak{}ERR\_\allowbreak{}INVALID\_\allowbreak{}ARGUMENT}. The GPFIFO is handed to RM as a GPU VA (\code{gpFifoOffset}), so it must first be mapped into this VA Space; USERD is given as a memory object plus an offset. The error notifier referenced by \code{hObjectError} is where RM writes error information when the channel faults; it may be empty.
  \item There is one doorbell page per device. All channels write to the same address, and the hardware tells channels apart by the token written. This mapping can also be set up earlier, for example during device-level initialization (Section~\ref{sec:4-4}), as long as it exists before the first doorbell write.
  \item Class numbers vary by architecture (table below). Different classes have different command sets, so the pushbuffer has to be built per architecture.
\end{itemize}

\begingroup\small
\begin{longtable}{@{}lll@{}}
\toprule
\textbf{Object} & \textbf{Ampere} & \textbf{Blackwell} \\
\midrule
\endhead
\bottomrule
\endfoot
channel & \code{AMPERE\_\allowbreak{}CHANNEL\_\allowbreak{}GPFIFO\_\allowbreak{}A} (C56F) & \code{BLACKWELL\_\allowbreak{}CHANNEL\_\allowbreak{}GPFIFO\_\allowbreak{}B} (CA6F) \\
compute engine & \code{AMPERE\_\allowbreak{}COMPUTE\_\allowbreak{}B} (C7C0) & \code{BLACKWELL\_\allowbreak{}COMPUTE\_\allowbreak{}B} (CEC0) \\
copy engine & \code{AMPERE\_\allowbreak{}DMA\_\allowbreak{}COPY\_\allowbreak{}B} (C7B5) & \code{BLACKWELL\_\allowbreak{}DMA\_\allowbreak{}COPY\_\allowbreak{}B} (CAB5) \\
\end{longtable}
\endgroup

\subsection{The Submission Protocol from Pushbuffer to Doorbell}\label{sec:5-3}

\subsubsection{Two Levels: GPFIFO and Pushbuffer}\label{sec:5-3-1}

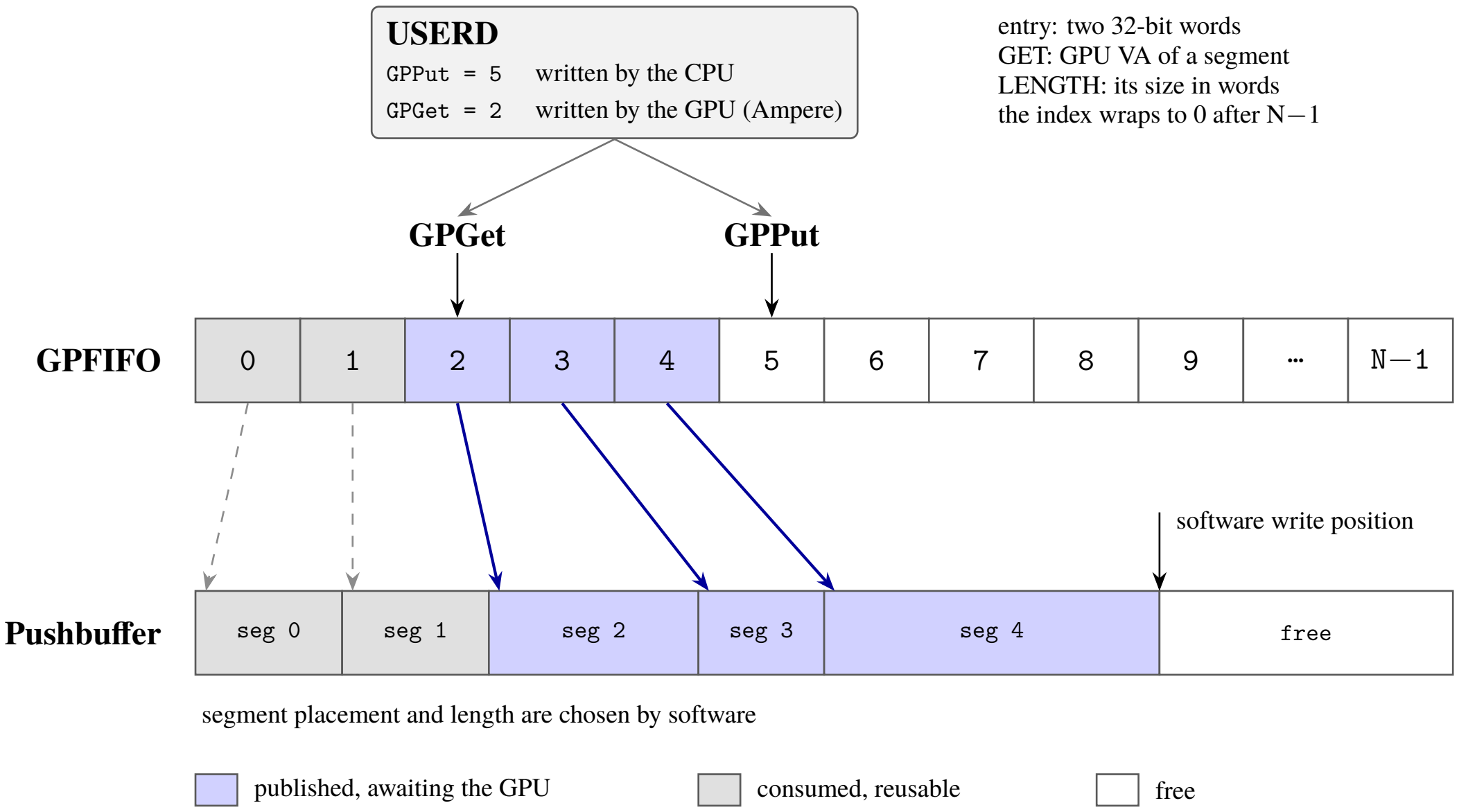
\begin{figure}[H]
  \centering
\begin{tikzpicture}[
    font=\footnotesize, >={Stealth[length=1.8mm]}, line width=0.5pt,
    cell/.style={draw=black!65, minimum width=10mm, minimum height=8mm, inner sep=0pt,
                 font=\footnotesize\ttfamily},
    lbl/.style={font=\scriptsize, inner sep=1.5pt, align=center},
    rowname/.style={font=\footnotesize\bfseries, anchor=east},
    swatch/.style={draw=black!65, minimum width=4mm, minimum height=3mm, inner sep=0pt},
  ]
  \node[draw=black!65, rounded corners=2pt, fill=black!5, align=left, inner sep=4pt] (U) at (6.0, 2.75)
    {\textbf{USERD}\\
     {\scriptsize\ttfamily GPPut = 5}\quad{\scriptsize written by the CPU}\\
     {\scriptsize\ttfamily GPGet = 2}\quad{\scriptsize written by the GPU (Ampere)}};
  \node[lbl, anchor=west, align=left] at (9.6, 2.75)
    {entry: two 32-bit words\\GET: GPU VA of a segment\\LENGTH: its size in words\\the index wraps to 0 after N$-$1};

  \node[rowname] at (1.8, 0) {GPFIFO};
  \foreach \k/\t/\c in {0/0/black!12, 1/1/black!12, 2/2/blue!18, 3/3/blue!18, 4/4/blue!18,
                        5/5/white, 6/6/white, 7/7/white, 8/8/white, 9/9/white,
                        10/{\dots}/white, 11/{N$-$1}/white}
    \node[cell, fill=\c] (E\k) at (2.5+\k, 0) {\t};
  \node[lbl, font=\footnotesize\bfseries] (GG) at (4.5, 1.2) {GPGet};
  \node[lbl, font=\footnotesize\bfseries] (GP) at (7.5, 1.2) {GPPut};
  \draw[->] (GG) -- (E2.north);
  \draw[->] (GP) -- (E5.north);
  \draw[->, black!55] (U.south) -- (GG.north);
  \draw[->, black!55] (U.south) -- (GP.north);

  \node[rowname] at (1.8, -2.6) {Pushbuffer};
  \foreach \a/\b/\t/\c in {2.0/3.4/seg 0/black!12, 3.4/4.8/seg 1/black!12,
                           4.8/6.8/seg 2/blue!18, 6.8/8.0/seg 3/blue!18,
                           8.0/11.2/seg 4/blue!18, 11.2/14.0/free/white}
    \draw[draw=black!65, fill=\c] (\a, -3.0) rectangle (\b, -2.2)
      node[pos=0.5, font=\scriptsize\ttfamily] {\t};
  \foreach \k/\x in {2/4.9, 3/6.9, 4/8.1}
    \draw[->, line width=0.8pt, blue!60!black] (E\k.south) -- (\x, -2.2);
  \foreach \k/\x in {0/2.1, 1/3.5}
    \draw[->, dashed, black!45] (E\k.south) -- (\x, -2.2);
  \draw[->] (11.2, -1.45) -- (11.2, -2.2);
  \node[lbl, anchor=west] at (11.3, -1.55) {software write position};
  \node[lbl, anchor=west] at (2.0, -3.4) {segment placement and length are chosen by software};

  \node[swatch, fill=blue!18] at (2.2, -4.1) {};
  \node[lbl, anchor=west] at (2.5, -4.1) {published, awaiting the GPU};
  \node[swatch, fill=black!12] at (7.0, -4.1) {};
  \node[lbl, anchor=west] at (7.3, -4.1) {consumed, reusable};
  \node[swatch, fill=white] at (10.8, -4.1) {};
  \node[lbl, anchor=west] at (11.1, -4.1) {free};
\end{tikzpicture}
  \caption{GPFIFO and pushbuffer. The GPFIFO is a ring of N entries of two 32-bit words (8 bytes) each. GPPut lives in USERD; GPGet reflects PBDMA consumption (written back to USERD on Ampere). Each entry in [GPGet, GPPut) references a pushbuffer segment by GET/LENGTH; software chooses the placement and length of the segments.}\label{fig:3}
\end{figure}

The commands of a submission reach the GPU through two levels of structure, the GPFIFO and the pushbuffer (Figure~\ref{fig:3}). The GPFIFO is the queue that the hardware reads directly; each entry records only the address and the length of one pushbuffer segment. The pushbuffer is the memory that holds the commands themselves. The capacity of the queue is therefore independent of the amount of commands: a submission may advance a single entry that points to hundreds of words. This resembles the ring buffer plus indirect buffer (IB) structure of AMD GPUs~\cite{amdgpu-ring}. The bit fields of an entry are defined in the class headers (\code{clc56f.h}, \code{clca6f.h}), and the fields used in this paper are the same on both generations. The capacity of the ring is set by the channel creation parameter \code{gpFifoEntries}, while the placement and length of pushbuffer segments are decided by software.

GPPut is the producer index; it is written to USERD by the CPU and points to the next writable entry. GPGet is the consumer index and reflects how far PBDMA has consumed. On Ampere the hardware writes it back to USERD, where the CPU can read it directly. The public USERD layout of Blackwell has no GPGet, and software has to maintain this progress itself with the help of completion (Section~\ref{sec:7-4}). The entries in the interval [GPGet, GPPut) have been published and are waiting to be read by the GPU; the rest are free. Before writing a new entry, the CPU uses GPGet to make sure the ring is not full.

\subsubsection{The Sequence of Submission and Consumption}\label{sec:5-3-2}

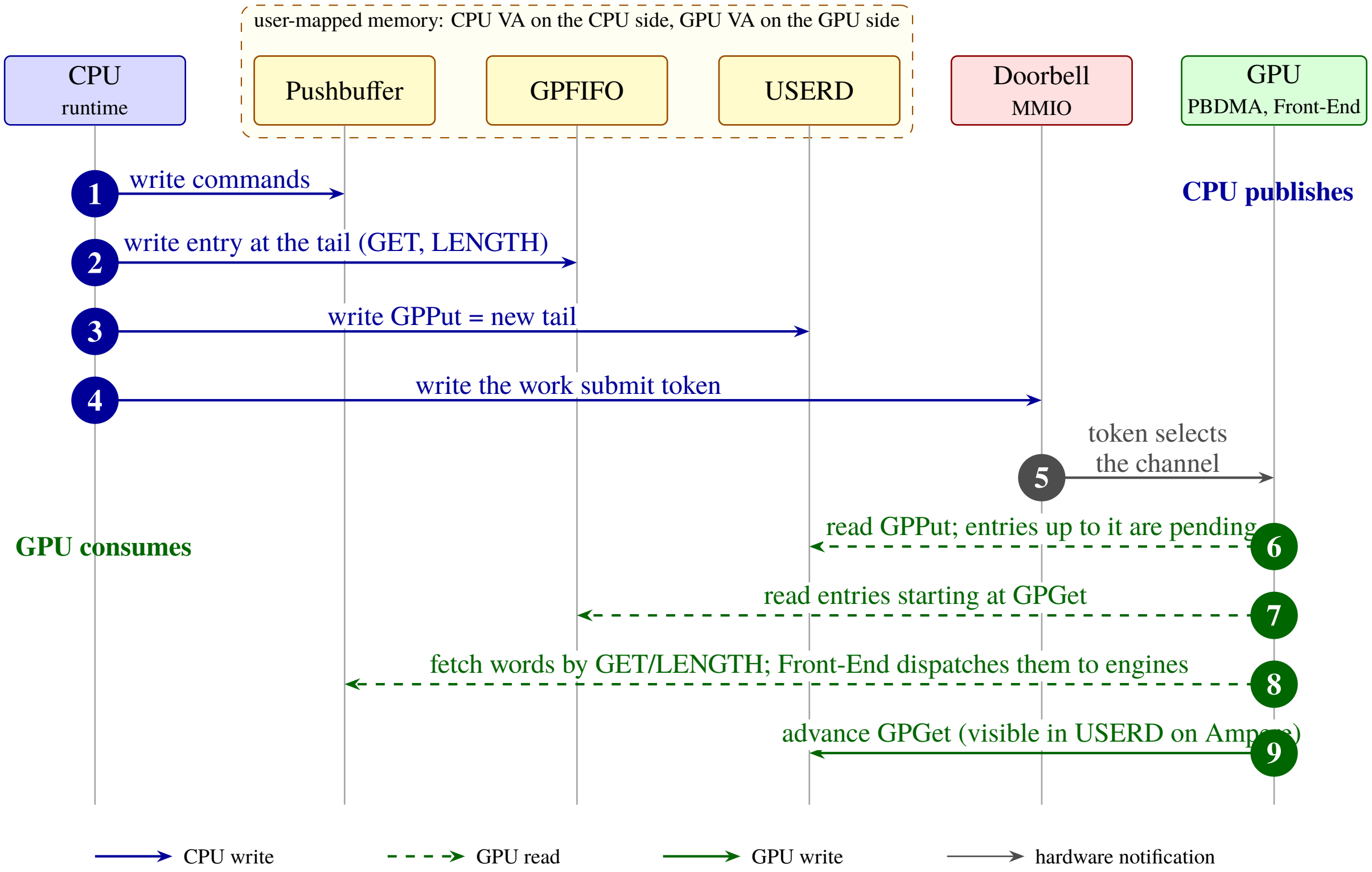
\begin{figure}[H]
  \centering
\begin{tikzpicture}[
    font=\footnotesize, >={Stealth[length=1.8mm]}, line width=0.5pt,
    actor/.style={draw=black!65, rounded corners=2pt, fill=black!5, align=center,
                  minimum width=21mm, minimum height=8mm, inner sep=2pt},
    lbl/.style={font=\footnotesize, fill=white, inner sep=1pt, align=center},
    num/.style={circle, text=white, inner sep=1.5pt, minimum size=5.5mm, font=\normalsize\bfseries},
    numc/.style={num, fill=blue!60!black},
    numg/.style={num, fill=green!40!black},
    numh/.style={num, fill=black!70},
    cpuw/.style={->, line width=0.8pt, blue!60!black},
    gpur/.style={->, line width=0.8pt, dashed, green!40!black},
    gpuw/.style={->, line width=0.8pt, green!40!black},
    grp/.style={draw=black!45, dashed, rounded corners=4pt, inner sep=4pt},
  ]
  \foreach \n/\x/\c/\d/\t in {
      CPU/0/blue!15/blue!60!black/{CPU\\{\scriptsize runtime}},
      PB/2.9/yellow!25/orange!60!black/Pushbuffer,
      GF/5.6/yellow!25/orange!60!black/GPFIFO,
      UD/8.3/yellow!25/orange!60!black/USERD,
      DB/11.0/red!12/red!55!black/{Doorbell\\{\scriptsize MMIO}},
      GPU/13.7/green!15/green!40!black/{GPU\\{\scriptsize PBDMA, Front-End}}} {
    \node[actor, fill=\c, draw=\d] (\n) at (\x, 0) {\t};
    \draw[black!35] (\n.south) -- (\x, -8.3);
  }
  \coordinate (MT) at (5.6, 0.85);
  \begin{scope}[on background layer]
    \node[grp, draw=orange!60!black, fill=yellow!6, fit=(PB)(UD)(MT)] (MEM) {};
  \end{scope}
  \node[font=\scriptsize, inner sep=1pt] at (5.6, 0.8)
    {user-mapped memory: CPU VA on the CPU side, GPU VA on the GPU side};

  \newcommand{\smsg}[7]{%
    \draw[#1] (#4, #3) -- node[lbl, above=0.5pt] {#7} (#5, #3);
    \node[#2] at (#4, #3) {#6};}

  \node[font=\footnotesize\bfseries, text=blue!60!black, anchor=east] at (14.75, -1.2) {CPU publishes};
  \smsg{cpuw}{numc}{-1.2}{0}{2.9}{1}{write commands}
  \smsg{cpuw}{numc}{-2.0}{0}{5.6}{2}{write entry at the tail (GET, LENGTH)}
  \smsg{cpuw}{numc}{-2.8}{0}{8.3}{3}{write GPPut = new tail}
  \smsg{cpuw}{numc}{-3.6}{0}{11.0}{4}{write the work submit token}

  \node[font=\footnotesize\bfseries, text=green!40!black, anchor=west] at (-1.05, -5.3) {GPU consumes};
  \smsg{->, line width=0.8pt, black!70}{numh}{-4.5}{11.0}{13.7}{5}{token selects\\the channel}
  \smsg{gpur}{numg}{-5.3}{13.7}{8.3}{6}{read GPPut; entries up to it are pending}
  \smsg{gpur}{numg}{-6.1}{13.7}{5.6}{7}{read entries starting at GPGet}
  \smsg{gpur}{numg}{-6.9}{13.7}{2.9}{8}{fetch words by GET/LENGTH; Front-End dispatches them to engines}
  \smsg{gpuw}{numg}{-7.7}{13.7}{8.3}{9}{advance GPGet (visible in USERD on Ampere)}

  \draw[cpuw] (0.0, -8.9) -- (0.9, -8.9) node[font=\scriptsize, right, text=black] {CPU write};
  \draw[gpur] (3.4, -8.9) -- (4.3, -8.9) node[font=\scriptsize, right, text=black] {GPU read};
  \draw[gpuw] (6.6, -8.9) -- (7.5, -8.9) node[font=\scriptsize, right, text=black] {GPU write};
  \draw[->, black!70] (9.9, -8.9) -- (10.8, -8.9)
    node[font=\scriptsize, right, text=black] {hardware notification};
\end{tikzpicture}
  \caption{Timeline of one command submission. Steps 1--4 (blue) are written by the CPU; steps 5--9 are carried out by the GPU. Solid lines are writes and dashed lines are reads. No step enters the kernel.}\label{fig:4}
\end{figure}

A submission takes nine steps (Figure~\ref{fig:4}; the numbers match the figure). The first four are done by the CPU and are all writes to user-mapped memory and the doorbell; the last five are done by the GPU.

\begin{enumerate}
  \item The CPU writes command words into a pushbuffer segment.
  \item The CPU writes an entry at the tail of the GPFIFO, giving the GPU VA (GET) and the length (LENGTH) of this segment.
  \item The CPU advances GPPut in USERD to the new tail.
  \item The CPU writes the work submit token of the channel to the doorbell.
  \item The hardware finds the corresponding channel from the token.
  \item The GPU reads GPPut of this channel; the entries between GPGet and GPPut have not been consumed yet.
  \item PBDMA reads these entries in order, starting at GPGet.
  \item PBDMA fetches the command words according to GET and LENGTH; the Front-End parses them and dispatches them to the corresponding engine.
  \item For every entry consumed, PBDMA advances GPGet (readable in USERD on Ampere).
\end{enumerate}

In steps 1 to 4, the write of each step must be visible to the GPU before the next step is published. GPPut and the doorbell have different jobs. GPPut is persistent queue state and says how far the new commands reach; the doorbell is a one-off event and says which channel to check, and the token written identifies only the channel and carries neither a PB address nor a length. Neither can be omitted: with GPPut alone the GPU does not know that it should look; with the doorbell alone the GPU sees no new entry.

The processing on the GPU side is not visible from user space; steps 5 to 9 follow the description in the public documentation~\cite{nv-open-gpu-doc}. An advancing GPGet only means that an entry has been taken; whether the commands have finished executing is decided by the completion mechanism of Section~\ref{sec:5-4}.

\subsection{Semaphore and Event Semantics}\label{sec:5-4}

The submission protocol of Section~\ref{sec:5-3} only establishes that commands have been taken by the GPU: an advancing GPGet means that PBDMA has read the entry, not that the engine has finished executing the commands in it. To know whether a command has completed, the CPU can only look at the results of its execution: either the target data have changed, or the GPU has written an agreed value to an agreed piece of memory. The latter is the semaphore mechanism.

One semaphore completion goes through four steps in time order.

\begin{enumerate}
  \item The CPU allocates a piece of completion memory, maps it on the CPU and the GPU side (Section~\ref{sec:4-6}) and sets it to an initial value that does not satisfy the completion condition.
  \item After the commands to be tracked, the CPU submits a semaphore release command on the same channel, giving the GPU VA of the completion memory and the expected payload.
  \item When the GPU reaches this command in channel order, it writes the payload to that GPU VA. In timestamp mode it also writes a timestamp after the payload, so the memory layout on the host side has to leave room for it.
  \item The CPU polls the CPU VA of the same memory; reading the payload means that this release has executed. Which work this confirms as complete depends on the synchronization between the release and the tracked operation. For the Inline DMA and Copy Engine copies of Section~\ref{sec:7}, the target data were always ready in our measurements when the payload was read. This does not hold for a kernel launch: a release placed after PCAS in the PB does not mean that the grid has finished, and the completion of the grid is indicated by the release in the QMD (Section~\ref{sec:6-5}).
\end{enumerate}

Polling by the CPU is the simplest way to implement ``wait for completion'' and is adequate for the validation in this paper. A complete runtime would not do this; there are other synchronization mechanisms that are more complex but more efficient.

With semaphores, the basic event semantics follow directly: an event record submits a semaphore release on the channel of the stream; an event query reads the completion memory once; an event synchronize polls until completion.

\section{Kernel Execution: from the Kernel Image to a Result Visible on the GPU}\label{sec:6}

The mechanisms of the previous two sections are enough to execute basic commands such as a semaphore release and a memcpy. This section discusses what else is needed to execute a kernel, using the minimal add kernel below as the example. It lets only the first thread write one result.

\begin{lstlisting}[language=C++]
__device__ volatile int g_add_scalar_bias = 5;

extern "C" __global__ void add_scalar(int a, int b, int* out) {
    if (blockIdx.x == 0 && blockIdx.y == 0 && blockIdx.z == 0 &&
        threadIdx.x == 0 && threadIdx.y == 0 && threadIdx.z == 0) {
        *out = a + b + g_add_scalar_bias;
    }
}
\end{lstlisting}

It covers three kinds of input at once (scalar parameters, a pointer parameter and a device global variable), and its output is a single word. A correct result shows that the paths for the code, the parameters, the address of the global variable and the completion notification all work in this example, without introducing additional variables such as shared memory or synchronization between multiple CTAs.

The operands of the earlier commands are written in the methods themselves, and the command processor has all of them once it has decoded a method. A kernel is different: it is a program that has to be split into CTAs according to the grid shape and distributed over the SMs. We call the part of the hardware responsible for this scheduling the compute front-end. Launching a kernel requires telling the hardware:

\begin{itemize}
  \item where the executable code is;
  \item where the parameters are, and how many registers, barriers and how much shared memory each CTA needs;
  \item the shape of the grid and of the block;
  \item in which part of the address space the two special kinds of memory, shared memory and local memory, are mapped, and where the backing of local memory is;
  \item where to write the completion signal after all CTAs have finished.
\end{itemize}

These items are packed into a structure with a fixed format, the QMD (96 32-bit words, 384 bytes, on Blackwell), which the runtime writes into GPU memory. The PB only passes its address with SEND\_\allowbreak{}PCAS\_\allowbreak{}A and then triggers reading and scheduling with SEND\_\allowbreak{}SIGNALING\_\allowbreak{}PCAS2\_\allowbreak{}B. Everything a kernel needs must therefore already be in GPU memory and have a GPU VA before PCAS takes effect, and these VAs must already have been written into the QMD or another agreed location. This section is organized around this point.

The work in this section was done on Blackwell (RTX 5060, sm\_\allowbreak{}120). Section~\ref{sec:6-1} explains where each item a kernel needs is placed; Section~\ref{sec:6-2} explains which of them come from the compiler output, the cubin; Section~\ref{sec:6-3} gives their layout in GPU memory; Section~\ref{sec:6-4} describes the fields of the QMD; Section~\ref{sec:6-5} gives the launch sequence and the completion check.

\subsection{Where the Operands of a Kernel Are}\label{sec:6-1}

\begin{figure}[H]
  \centering
\begin{tikzpicture}[
    font=\footnotesize, >={Stealth[length=1.8mm]}, line width=0.5pt,
    box/.style={draw=black!65, rounded corners=2pt, align=center, inner sep=3pt},
    pb/.style={box, fill=blue!7, minimum width=42mm},
    qmd/.style={box, fill=orange!10, minimum width=42mm},
    bank/.style={box, fill=green!8},
    tgt/.style={box, fill=black!5, minimum width=30mm, minimum height=6mm},
    lbl/.style={font=\scriptsize, inner sep=1.5pt},
  ]
  \node[pb]  (PB)  at (2.2, 0)
    {\textbf{Level 1: pushbuffer methods}\\launch sequence\\{\scriptsize decoded by the command processor}};
  \node[qmd] (QMD) at (2.2, -2.85)
    {\textbf{Level 2: QMD}\\96 words in GPU memory\\{\scriptsize read by the compute front-end}};
  \node[bank, minimum width=36mm] (B0) at (2.2, -5.65)
    {bank 0\\0x2f0 / 0x2f8: window bases\\0x388: out};
  \node[bank, minimum width=30mm] (B4) at (2.2, -7.6) {bank 4\\global variable address};
  \coordinate (g3b) at ($(B4.south)+(0,-0.5)$);
  \begin{scope}[on background layer]
    \node[draw=green!45!black, dashed, rounded corners=4pt, fill=green!3,
          fit=(B0)(B4)(g3b), inner sep=5pt] (G3) {};
  \end{scope}
  \node[anchor=south, align=center, font=\scriptsize] at ($(G3.south)+(0,0.5mm)$)
    {\textbf{Level 3: constant bank contents}, read by the kernel code};

  \node[tgt] (L)    at (10.5,  0.35) {local memory backing};
  \node[tgt] (CODE) at (10.5, -2.45) {code};
  \node[tgt] (C)    at (10.5, -3.25) {completion memory};
  \node[tgt] (OUT)  at (10.5, -6.0)  {\texttt{out}};
  \node[tgt] (G)    at (10.5, -7.6)  {global variable};
  \node[tgt, rounded corners=7pt, minimum width=26mm] (W) at (14.3, -2.85)
    {window bases\\(shared, local)};

  \draw[->] ($(PB.east)+(0,0.35)$) -- node[lbl, above] {SET\_SHADER\_LOCAL\_MEMORY} (L.west);
  \draw[->] ($(PB.east)+(0,-0.35)$) -- (W.north |- 0,-0.35)
    node[lbl, above, pos=0.86] {SET\_*\_WINDOW} -- (W.north);
  \draw[->] (PB.south) -- node[lbl, right] {SEND\_PCAS\_A: address of the QMD} (QMD.north);

  \draw[->] (QMD.east |- CODE) -- node[lbl, above] {PROGRAM\_ADDRESS} (CODE.west);
  \draw[->] (QMD.east |- C) -- node[lbl, above] {RELEASE\_SEMAPHORE0\_ADDR} (C.west);
  \draw[->] (QMD.south) -- node[lbl, right, pos=0.45] {CONSTANT\_BUFFER\_ADDR[0]} (B0.north);
  \draw[->] (QMD.west) -- ++(-0.45,0) coordinate (k) |- (B4.west)
    node[lbl, pos=0.25, above, sloped] {CONSTANT\_BUFFER\_ADDR[4]};

  \draw[->] (B0.east |- OUT) -- node[lbl, above] {parameter at 0x388} (OUT.west);
  \draw[->] (B4.east) -- node[lbl, above] {relocated word} (G.west);
  \draw[->, dashed] ($(B0.east)+(0,0.35)$) -- (W.south |- 0,-5.3) -- (W.south)
    node[lbl, right, pos=0.5] {must match};
\end{tikzpicture}
  \caption{Where the operands of a kernel live. Only the address of the QMD is in the pushbuffer; the QMD points to the code, the constant banks and the completion memory; the contents of the constant banks point to the output and the global variable. The window bases are given both by methods and in bank 0; the dashed line marks that the two must match.}\label{fig:5}
\end{figure}
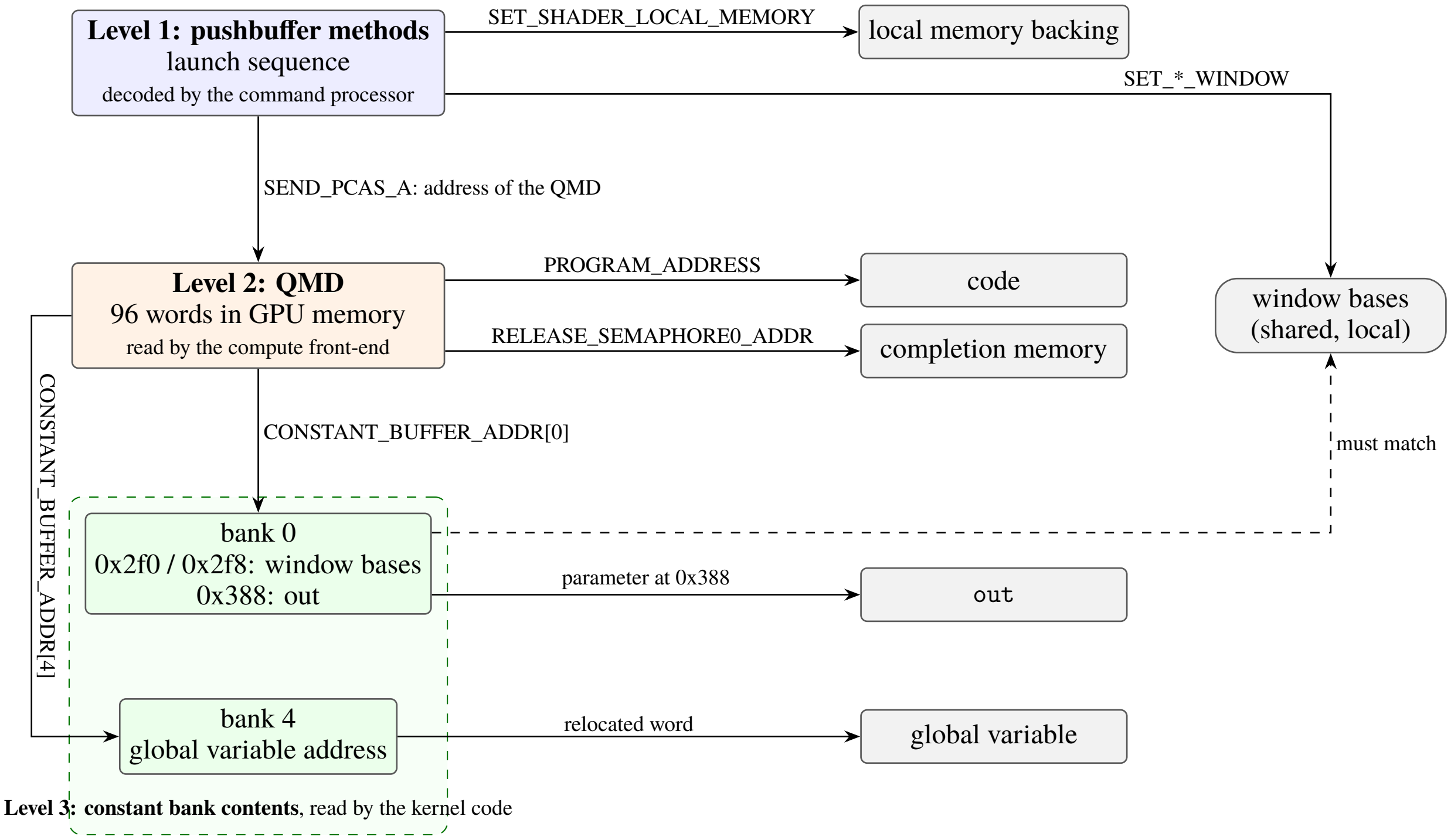

Everything a kernel needs is behind a pointer, at most three levels away. Take \code{*out = a + b + g\_\allowbreak{}add\_\allowbreak{}scalar\_\allowbreak{}bias} from the example. To execute this line an SM needs five things: the instructions themselves, the values of \code{a} and \code{b}, the address of \code{out}, the address of the global variable, and where to report when it is done. The hardware finds them in the following order (Figure~\ref{fig:5}).

\begin{enumerate}
  \item The first level is the methods in the PB. Only one is directly related to the kernel: SEND\_\allowbreak{}PCAS\_\allowbreak{}A, which carries the address of the QMD.
  \item The second level is the QMD. It holds three addresses: where the code is, where the constant banks are, and where to write the completion signal.
  \item The third level is the contents of the constant banks, which the compiled code reads itself. They hold two more addresses: the parameter area of bank 0 says where \code{out} points, and bank 4 says where the global variable is. The values of \code{a} and \code{b} are in the parameter area of bank 0 as well.
\end{enumerate}

Two further items, related to local memory and shared memory, do not go through the QMD and are set directly by methods: the backing of local memory, and the bases of two address windows. A window here is an agreed interval of the GPU virtual address space: when kernel code accesses shared memory or local memory, it uses addresses that fall inside the corresponding window, and the hardware redirects such accesses to the actual shared or local memory. A window is not a piece of allocated memory; the runtime only has to tell the hardware where each of the two intervals starts. The window bases are written a second time in bank 0, because the code also uses them when it accesses these two kinds of memory; the two copies must agree.

The table below lists where each of the nine addresses is written and how it is encoded; details are in the sections indicated.

\begingroup\small
\begin{xltabular}{\linewidth}{@{}>{\hsize=0.80\hsize\raggedright\arraybackslash}X>{\hsize=1.50\hsize\raggedright\arraybackslash}X>{\hsize=0.70\hsize\raggedright\arraybackslash}Xl@{}}
\toprule
\textbf{Item} & \textbf{Its address is written in} & \textbf{Encoding} & \textbf{Details} \\
\midrule
\endhead
\bottomrule
\endfoot
QMD & method SEND\_\allowbreak{}PCAS\_\allowbreak{}A & >{}> 8, one word & \S\ref{sec:6-5} \\
local memory backing & method SET\_\allowbreak{}SHADER\_\allowbreak{}LOCAL\_\allowbreak{}MEMORY\_\allowbreak{}A/B & high / low word & \S\ref{sec:6-3} \\
shared and local window bases & methods SET\_\allowbreak{}SHADER\_\allowbreak{}SHARED/LOCAL\_\allowbreak{}MEMORY\_\allowbreak{}WINDOW\_\allowbreak{}A/B; copy in bank 0 at 0x2f0, 0x2f8 & high / low word; raw 64-bit & \S\ref{sec:6-3} \\
code & QMD field PROGRAM\_\allowbreak{}ADDRESS & >{}> 4 & \S\ref{sec:6-4} \\
bank 0 & QMD field CONSTANT\_\allowbreak{}BUFFER\_\allowbreak{}ADDR[0] & >{}> 6 & \S\ref{sec:6-3} \\
bank 4 & QMD field CONSTANT\_\allowbreak{}BUFFER\_\allowbreak{}ADDR[4] & >{}> 6 & \S\ref{sec:6-3} \\
completion memory & QMD field RELEASE\_\allowbreak{}SEMAPHORE0\_\allowbreak{}ADDR & unshifted & \S\ref{sec:6-5} \\
\code{out} & bank 0 at 0x388, in the parameter area & raw 64-bit & \S\ref{sec:6-2} \\
global variable & bank 4 at offset 0, by relocation & raw 64-bit & \S\ref{sec:6-3} \\
\end{xltabular}
\endgroup

This structure of pointers to pointers imposes a direct constraint: preparation must proceed from the inside out. Whatever is pointed to must have an address before that address can be written into what points to it. The global variable area and \code{out} must have addresses before the contents of the constant banks can be filled in; the code, the constant banks and the completion memory must have addresses before the QMD can be built; and the PB can be encoded only after the QMD and the local memory backing are ready.
\subsection{The Kernel Image: What the cubin Provides}\label{sec:6-2}

A cubin is an ELF file that the runtime parses when a module is loaded (\code{cuModuleLoadData}). To execute a kernel from scratch, one has to know which of its sections and fields the hardware and the QMD need. For the add kernel, the following has to be read.

\begingroup\small
\begin{xltabular}{\linewidth}{@{}>{\hsize=0.76\hsize\raggedright\arraybackslash}X>{\hsize=0.83\hsize\raggedright\arraybackslash}X>{\hsize=1.41\hsize\raggedright\arraybackslash}X@{}}
\toprule
\textbf{Section or field} & \textbf{Value in this example} & \textbf{Use} \\
\midrule
\endhead
\bottomrule
\endfoot
\code{.text.add\_\allowbreak{}scalar} & 512 bytes of SASS & uploaded to the code area; QMD PROGRAM\_\allowbreak{}ADDRESS points to it \\
\code{sh\_\allowbreak{}flags} bits 24:20 of \code{.text} & 0 & number of barriers used by the kernel; goes into QMD BARRIER\_\allowbreak{}COUNT \\
\code{EIATTR\_\allowbreak{}REGCOUNT} in \code{.nv.info} & 10 & registers per thread; goes into QMD REGISTER\_\allowbreak{}COUNT \\
\code{EIATTR\_\allowbreak{}PARAM\_\allowbreak{}CBANK} & bank 0, offset 0x380, length 16 & location of the user parameters in bank 0 \\
\code{EIATTR\_\allowbreak{}KPARAM\_\allowbreak{}INFO} $\times$ 3 & a@0 (4 bytes), b@4 (4 bytes), out@8 (8 bytes) & offset and size of each parameter in the parameter area; determines how the \code{kernelParams} of \code{cuLaunchKernel} are copied in \\
\code{.nv.constant4} and \code{.rela.nv.constant4} & 8 bytes; one \code{R\_\allowbreak{}CUDA\_\allowbreak{}64}, symbol \code{g\_\allowbreak{}add\_\allowbreak{}scalar\_\allowbreak{}bias}, offset 0 & contents of bank 4, whose 8 bytes are rewritten to the GPU VA of the global variable area \\
\code{.nv.global.init} and symbol table & 4 bytes, initial value 5; symbol \code{g\_\allowbreak{}add\_\allowbreak{}scalar\_\allowbreak{}bias} at offset 0, size 4 & initial value and layout of the global variable area; also what \code{cuModuleGetGlobal} looks up \\
\end{xltabular}
\endgroup

The encoding of \code{.nv.info} has no official documentation, but its format can be obtained by checking it item by item against the output of \code{cuobjdump}:

\begin{itemize}
  \item every entry starts with a 1-byte format code and a 1-byte attribute code;
  \item format code 0x01 has no data, 0x02 and 0x03 carry 2 bytes of data, and 0x04 carries a 2-byte length followed by variable-length data.
\end{itemize}

This example uses four attributes, encoded as follows.

\begingroup\small
\begin{longtable}{@{}lll@{}}
\toprule
\textbf{Attribute} & \textbf{Code} & \textbf{Meaning} \\
\midrule
\endhead
\bottomrule
\endfoot
\code{EIATTR\_\allowbreak{}PARAM\_\allowbreak{}CBANK} & 0x0a & constant bank and offset of the parameter area \\
\code{EIATTR\_\allowbreak{}KPARAM\_\allowbreak{}INFO} & 0x17 & offset and size of one parameter \\
\code{EIATTR\_\allowbreak{}CBANK\_\allowbreak{}PARAM\_\allowbreak{}SIZE} & 0x19 & total size of the parameters \\
\code{EIATTR\_\allowbreak{}REGCOUNT} & 0x2f & registers per thread \\
\end{longtable}
\endgroup

What the cubin does not provide is just as important. The following is not in the image and can only be supplied by the runtime:

\begin{itemize}
  \item the bases of the two address windows for shared memory and local memory (Section~\ref{sec:6-1});
  \item the contents of the driver prefix, the first 0x380 bytes of bank 0;
  \item the per-thread size and the total amount of local memory;
  \item the SM configuration of shared memory (the size of static shared memory is in the cubin and is 0 in this example; this example does not involve this kind of QMD configuration);
  \item all remaining fields of the QMD.
\end{itemize}

This boundary shows the division of labour between the compiler and the runtime: the cubin only describes what the program needs (registers, barriers, parameter layout, constant data), while where things are, how large they are and how they are handed to the hardware is decided by the runtime. Of these, the window bases, the prefix of bank 0, the runtime-determined part of the per-thread local size and the shared memory configuration have no official documentation; the cubin does not contain them and RM does not return them.

\subsection{Layout in GPU Memory}\label{sec:6-3}

Before a kernel is launched, four things have to be prepared in GPU memory: the code area, the constant area, the global variable area and the QMD, plus a local memory backing for use by the hardware. The code area is the code length rounded up to 4 KiB plus one more page (8 KiB in total in this example); the extra page is left for instruction prefetch. The alignment requirements of the blocks come from the encoding units of the QMD fields, see Section~\ref{sec:6-4}. This section describes the constant area, whose contents the runtime has to fill in, and the handling of global variables and local memory.

\subsubsection{Layout of the Constant Area}\label{sec:6-3-1}

The constant area of this example is one 4 KiB block of GPU memory: bank 0 starts at offset 0 and bank 4 is placed at offset 0x400. The first 0x380 bytes of bank 0 are a prefix reserved for the runtime, and the user parameters start at 0x380. The layout is as follows.

\begingroup\small
\begin{xltabular}{\linewidth}{@{}l>{\hsize=0.70\hsize\raggedright\arraybackslash}X>{\hsize=1.30\hsize\raggedright\arraybackslash}X@{}}
\toprule
\textbf{Offset} & \textbf{Contents} & \textbf{Notes} \\
\midrule
\endhead
\bottomrule
\endfoot
0x2f0 & shared memory window base (u64) & 0x7294\_\allowbreak{}0000\_\allowbreak{}0000; same value as in SET\_\allowbreak{}SHADER\_\allowbreak{}SHARED\_\allowbreak{}MEMORY\_\allowbreak{}WINDOW \\
0x2f8 & local memory window base (u64) & 0x7293\_\allowbreak{}0000\_\allowbreak{}0000; same value as in SET\_\allowbreak{}SHADER\_\allowbreak{}LOCAL\_\allowbreak{}MEMORY\_\allowbreak{}WINDOW \\
0x37c & 0x00fffdc0 (u32) & meaning unknown; written as is \\
0x380 & parameters a, b, out & placed at the \code{EIATTR\_\allowbreak{}KPARAM\_\allowbreak{}INFO} offsets, 16 bytes in total \\
0x400 & bank 4, 8 bytes & address of the global variable (\S\ref{sec:6-3-2}) \\
\end{xltabular}
\endgroup

Of the prefix, we write only the three fields in the table above; the remaining bytes are 0. Section~\ref{sec:6-1} explains why the window bases appear both in methods and in bank 0. Placing the two banks in the same block of memory and re-sending them together with Inline DMA at every launch saves one allocation; it is not required by the mechanism.

\subsubsection{Global Variables and the Relocation of Bank 4}\label{sec:6-3-2}

\code{g\_\allowbreak{}add\_\allowbreak{}scalar\_\allowbreak{}bias} is a device global whose GPU VA is not known until the module is loaded. The compiled code therefore does not reference it directly: it first reads the address from \code{c[0x4][0x0]} (the first 64-bit word of bank 4) and then loads through this address. For this purpose the cubin provides the \code{.nv.constant4} section (an 8-byte placeholder) and one \code{R\_\allowbreak{}CUDA\_\allowbreak{}64} relocation in \code{.rela.nv.constant4}, with offset 0, that refers to a symbol in \code{.nv.global.init}.

When the runtime loads the module, it first allocates the global variable area for \code{.nv.global.init} and uploads the initial values, then writes the GPU VA of the global variable area in little-endian order at offset 0 of bank 4, and finally binds bank 4 in the QMD (Section~\ref{sec:6-4}). Our implementation writes the base address of the global variable area: in this example the offset of the symbol within the area is 0; with several global variables, the offset of each symbol has to be added.

Bank 4 and bank 0 are updated at different times. The parameters in bank 0 change at every launch; the contents of bank 4 depend only on the address assignment at load time and do not change afterwards. When \code{cuMemcpyHtoD} rewrites a global variable, it changes the global variable area, and the address in bank 4 stays the same.

The bank number 4 comes from the section name in the cubin. The QMD 5.0 header defines identical fields for the 8 constant bank slots, and the runtime simply binds the bank number given by the section name. Using bank 0 for parameters and bank 4 for the addresses of global variables is a convention between the compiler and the runtime.

\subsubsection{Size of Local Memory}\label{sec:6-3-3}

The size of local memory is determined by the SM topology, which is queried with \code{NV2080\_\allowbreak{}CTRL\_\allowbreak{}CMD\_\allowbreak{}GR\_\allowbreak{}GET\_\allowbreak{}INFO} (number of GPCs, TPCs per GPC, SMs per TPC, maximum warps per SM, and SM version). The backing is divided into one share per TPC: the number of bytes per TPC is determined by the per-thread local size (0x240 bytes in this example; the same value is also written into the QMD), the number of warps per SM and the number of SMs per TPC. The number of TPCs is the upper limit reported by RM, and the backing is allocated for the full configuration. On the RTX 5060 of this example, RM reports 12 GPCs $\times$ 8 TPCs $\times$ 2 SMs with 48 warps per SM, which gives 1,769,472 bytes per TPC and 162 MiB for 96 TPCs. The launch sequence passes both the number of bytes per TPC and the number of TPCs to the hardware.

\subsection{Fields of the QMD}\label{sec:6-4}

The QMD is the descriptor of a kernel and the point where most of the GPU VAs of Section~\ref{sec:6-1} come together. Blackwell uses QMD 5.0, which has 96 32-bit words; its fields are defined in the public header \code{clcec0qmd.h}~\cite{nv-open-gpu-doc}. The table below lists the fields set in this example, one field or one group of similar fields per row.

\begingroup\footnotesize
\begin{xltabular}{\linewidth}{@{}>{\hsize=1.25\hsize\raggedright\arraybackslash}X>{\hsize=0.95\hsize\raggedright\arraybackslash}Xl>{\hsize=0.80\hsize\raggedright\arraybackslash}X@{}}
\toprule
\textbf{Field} & \textbf{Value in this example} & \textbf{Unit} & \textbf{Source} \\
\midrule
\endhead
\bottomrule
\endfoot
\multicolumn{4}{@{}l}{\textit{Identity}} \\
QMD\_\allowbreak{}MAJOR\_\allowbreak{}VERSION, QMD\_\allowbreak{}MINOR\_\allowbreak{}VERSION & 5, 0 & & QMD 5.0 \\
QMD\_\allowbreak{}TYPE & GRID\_\allowbreak{}CTA & & compute grid \\
QMD\_\allowbreak{}GROUP\_\allowbreak{}ID & 0x3f & & fixed value \\
SASS\_\allowbreak{}VERSION & 0xa4 & & SM version 0xa04 reported by RM \\
\midrule
\multicolumn{4}{@{}l}{\textit{Grid shape}} \\
GRID\_\allowbreak{}WIDTH, GRID\_\allowbreak{}HEIGHT, GRID\_\allowbreak{}DEPTH & 1, 1, 1 & & launch arguments \\
CTA\_\allowbreak{}THREAD\_\allowbreak{}DIMENSION0, 1, 2 & 1, 1, 1 & & launch arguments \\
\midrule
\multicolumn{4}{@{}l}{\textit{Resources}} \\
REGISTER\_\allowbreak{}COUNT & 10 & & cubin \\
BARRIER\_\allowbreak{}COUNT & 1 & & cubin gives 0; raised to at least 1 \\
SHARED\_\allowbreak{}MEMORY\_\allowbreak{}SIZE\_\allowbreak{}SHIFTED7 & 8 (1 KiB) & 128 B & fixed value \\
MIN\_\allowbreak{}SM\_\allowbreak{}CONFIG\_\allowbreak{}SHARED\_\allowbreak{}MEM\_\allowbreak{}SIZE & 9 & & fixed value \\
TARGET\_\allowbreak{}SM\_\allowbreak{}CONFIG\_\allowbreak{}SHARED\_\allowbreak{}MEM\_\allowbreak{}SIZE & 9 & & fixed value \\
MAX\_\allowbreak{}SM\_\allowbreak{}CONFIG\_\allowbreak{}SHARED\_\allowbreak{}MEM\_\allowbreak{}SIZE & 0x1a & & fixed value \\
SHADER\_\allowbreak{}LOCAL\_\allowbreak{}MEMORY\_\allowbreak{}HIGH\_\allowbreak{}SIZE\_\allowbreak{}SHIFTED4 & 0x24 (0x240 bytes) & 16 B & fixed value \\
\midrule
\multicolumn{4}{@{}l}{\textit{Program}} \\
PROGRAM\_\allowbreak{}ADDRESS\_\allowbreak{}LOWER/UPPER\_\allowbreak{}SHIFTED4 & GPU VA of the code & 16 B & code area \\
PROGRAM\_\allowbreak{}PREFETCH\_\allowbreak{}ADDR\_\allowbreak{}LOWER/UPPER\_\allowbreak{}SHIFTED & GPU VA of the code & 256 B & code area \\
PROGRAM\_\allowbreak{}PREFETCH\_\allowbreak{}SIZE & 2 & 256 B & code length rounded up \\
\midrule
\multicolumn{4}{@{}l}{\textit{Constant banks (set for bank 0 and bank 4)}} \\
CONSTANT\_\allowbreak{}BUFFER\_\allowbreak{}ADDR\_\allowbreak{}LOWER/UPPER\_\allowbreak{}SHIFTED6 & bank 0: base of the constant area; bank 4: base + 0x400 & 64 B & constant area (\S\ref{sec:6-3-1}) \\
CONSTANT\_\allowbreak{}BUFFER\_\allowbreak{}SIZE\_\allowbreak{}SHIFTED4 & bank 0: 0x39 (0x390 bytes); bank 4: 1 (8 bytes rounded up to 16) & 16 B & cubin \\
CONSTANT\_\allowbreak{}BUFFER\_\allowbreak{}VALID, CONSTANT\_\allowbreak{}BUFFER\_\allowbreak{}INVALIDATE & 1, 1 & & fixed value \\
\midrule
\multicolumn{4}{@{}l}{\textit{Caches and miscellaneous}} \\
INVALIDATE\_\allowbreak{}* (six cache fields) & TRUE & & fixed value \\
CWD\_\allowbreak{}MEMBAR\_\allowbreak{}TYPE & L1\_\allowbreak{}SYSMEMBAR & & fixed value \\
API\_\allowbreak{}VISIBLE\_\allowbreak{}CALL\_\allowbreak{}LIMIT & NO\_\allowbreak{}CHECK & & fixed value \\
SAMPLER\_\allowbreak{}INDEX & VIA\_\allowbreak{}HEADER\_\allowbreak{}INDEX & & fixed value \\
\midrule
\multicolumn{4}{@{}l}{\textit{Completion}} \\
RELEASE\_\allowbreak{}ENABLE[0] & 1 & & fixed value \\
RELEASE\_\allowbreak{}STRUCTURE\_\allowbreak{}SIZE[0] & SEMAPHORE\_\allowbreak{}ONE\_\allowbreak{}WORD & & fixed value \\
RELEASE\_\allowbreak{}MEMBAR\_\allowbreak{}TYPE[0] & FE\_\allowbreak{}SYSMEMBAR & & fixed value \\
RELEASE\_\allowbreak{}SEMAPHORE0\_\allowbreak{}ADDR\_\allowbreak{}LOWER/UPPER & GPU VA of the completion memory, unshifted & & completion memory (\S\ref{sec:5-4}) \\
RELEASE\_\allowbreak{}SEMAPHORE0\_\allowbreak{}PAYLOAD\_\allowbreak{}LOWER & payload of this launch & & per-launch counter (\S\ref{sec:5-4}) \\
\end{xltabular}
\endgroup

A field with the suffix SHIFTED stores the value shifted right by the unit given in the ``Unit'' column, so the corresponding object has to be aligned to that unit. The address of the QMD itself is passed by SEND\_\allowbreak{}PCAS\_\allowbreak{}A shifted right by 8 bits in a single 32-bit word, so the QMD has to be aligned to 256 bytes and must lie within 40 bits of address. In the Source column, fields marked ``fixed value'' take a fixed value in our implementation and do not vary with the kernel or the call arguments; the other fields come from the cubin, the call arguments, query results from RM or the address of some block of memory.

\subsection{Launch Sequence and Completion Check}\label{sec:6-5}

Launching a kernel is still one submission as in Section~\ref{sec:5-3}: write the PB, write a GPFIFO entry, advance GPPut and write the doorbell. The four steps do not change; only the contents of the PB do. In this example one PB segment contains the following methods in order.

\begingroup\small
\begin{xltabular}{\linewidth}{@{}l>{\hsize=0.96\hsize\raggedright\arraybackslash}X>{\hsize=0.84\hsize\raggedright\arraybackslash}X>{\hsize=1.20\hsize\raggedright\arraybackslash}X@{}}
\toprule
\textbf{\#} & \textbf{Method} & \textbf{Data} & \textbf{Purpose} \\
\midrule
\endhead
\bottomrule
\endfoot
1 & Inline DMA (\S\ref{sec:7-5-3}) $\times$ 2 & constant area, 4 KiB; QMD, 384 bytes & uploads this launch's parameters and descriptor to GPU memory \\
2 & SET\_\allowbreak{}OBJECT & engine id of the compute class & binds the compute subchannel \\
3 & WAIT\_\allowbreak{}FOR\_\allowbreak{}IDLE & 0 & waits for the uploads of step 1 \\
4 & SET\_\allowbreak{}SHADER\_\allowbreak{}SHARED\_\allowbreak{}MEMORY\_\allowbreak{}WINDOW\_\allowbreak{}A/B; SET\_\allowbreak{}SHADER\_\allowbreak{}LOCAL\_\allowbreak{}MEMORY\_\allowbreak{}WINDOW\_\allowbreak{}A/B & the two window bases & where the two windows sit in GPU VA; same values as in bank 0 \\
5 & SET\_\allowbreak{}SHADER\_\allowbreak{}LOCAL\_\allowbreak{}MEMORY\_\allowbreak{}A/B & GPU VA of the local memory backing & the storage behind the local window \\
6 & SET\_\allowbreak{}SHADER\_\allowbreak{}LOCAL\_\allowbreak{}MEMORY\_\allowbreak{}NON\_\allowbreak{}THROTTLED\_\allowbreak{}A/B/C & bytes per TPC; number of TPCs & how the backing is split per TPC \\
7 & INVALIDATE\_\allowbreak{}SHADER\_\allowbreak{}CACHES\_\allowbreak{}NO\_\allowbreak{}WFI & INSTRUCTION, GLOBAL\_\allowbreak{}DATA, CONSTANT bits & drops cached code and constants \\
8 & SEND\_\allowbreak{}PCAS\_\allowbreak{}A & GPU VA of the QMD >{}> 8 & hands the QMD to the compute front-end \\
9 & SEND\_\allowbreak{}SIGNALING\_\allowbreak{}PCAS2\_\allowbreak{}B & PCAS\_\allowbreak{}ACTION = PREFETCH\_\allowbreak{}SCHEDULE & trigger: fetch the QMD and schedule \\
10 & semaphore release (\S\ref{sec:5-4}) & GPU VA of the software GPGet; the GPPut value after this submission & Blackwell only, not part of the launch protocol: marks the PB segment as consumed (\S\ref{sec:7-4}) \\
\end{xltabular}
\endgroup

Steps 1, 3 and 7 are added because the data of this launch and the commands are in the same PB segment: the data are written by Inline DMA and the commands then read the same GPU memory, so the sequence first waits for the writes to finish (WAIT\_\allowbreak{}FOR\_\allowbreak{}IDLE), then invalidates the caches (INVALIDATE) and only then sends PCAS. Steps 4 to 6 set channel-level state, which our implementation re-sends at every launch.

\subsubsection{Order of Processing on the Hardware Side}\label{sec:6-5-1}

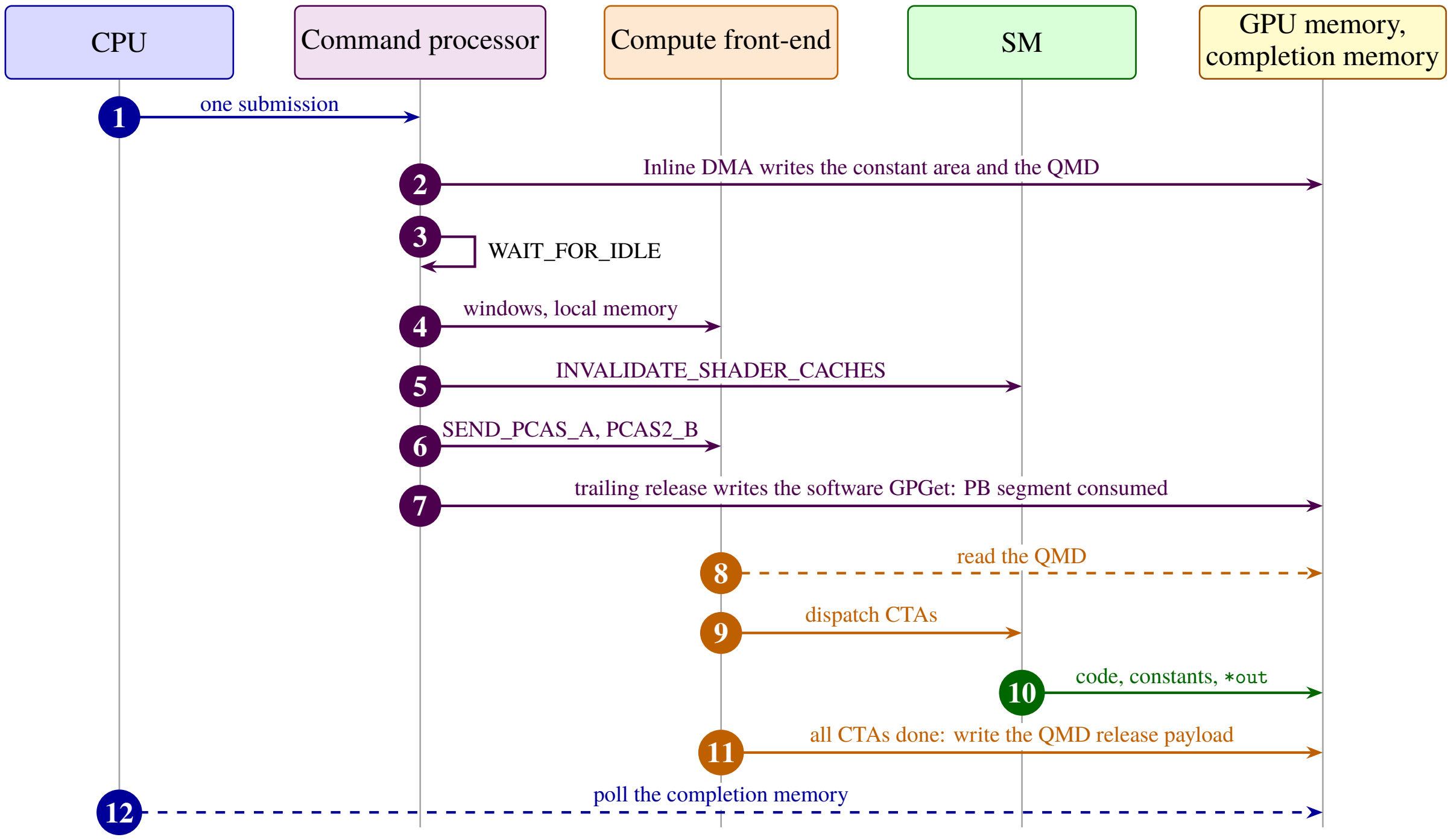
\begin{figure}[H]
  \centering
\begin{tikzpicture}[yscale=0.82,
    font=\footnotesize, >={Stealth[length=1.8mm]}, line width=0.5pt,
    actor/.style={rounded corners=2pt, align=center, minimum width=25mm, minimum height=8mm,
                  inner sep=2pt},
    lbl/.style={font=\scriptsize, fill=white, inner sep=1pt, align=center},
    num/.style={circle, text=white, inner sep=1.2pt, minimum size=4.6mm, font=\footnotesize\bfseries},
    ncpu/.style={num, fill=blue!60!black},   ncp/.style={num, fill=violet!60!black},
    ncf/.style={num, fill=orange!75!black},  nsm/.style={num, fill=green!40!black},
    acpu/.style={->, line width=0.8pt, blue!60!black},
    acp/.style={->, line width=0.8pt, violet!60!black},
    acf/.style={->, line width=0.8pt, orange!75!black},
    asm/.style={->, line width=0.8pt, green!40!black},
  ]
  \foreach \n/\x/\c/\d/\t in {
      CPU/0/blue!15/blue!60!black/CPU,
      CP/3.3/violet!12/violet!60!black/{Command processor},
      CF/6.6/orange!18/orange!75!black/{Compute front-end},
      SM/9.9/green!15/green!40!black/SM,
      MEM/13.2/yellow!25/orange!60!black/{GPU memory,\\completion memory}} {
    \node[actor, fill=\c, draw=\d] (\n) at (\x, 0) {\t};
    \draw[black!35] (\n.south) -- (\x, -10.5);
  }

  \newcommand{\lmsg}[7]{%
    \draw[#1] (#4, #3) -- node[lbl, above=0.5pt] {#7} (#5, #3);
    \node[#2] at (#4, #3) {#6};}

  \lmsg{acpu}{ncpu}{-1.0}{0}{3.3}{1}{one submission}
  \lmsg{acp}{ncp}{-1.9}{3.3}{13.2}{2}{Inline DMA writes the constant area and the QMD}
  \draw[acp] (3.3, -2.6) -- ++(0.6, 0) -- ++(0, -0.4) -- ++(-0.6, 0);
  \node[lbl, anchor=west] at (4.0, -2.8) {WAIT\_FOR\_IDLE};
  \node[ncp] at (3.3, -2.6) {3};
  \lmsg{acp}{ncp}{-3.8}{3.3}{6.6}{4}{windows, local memory}
  \lmsg{acp}{ncp}{-4.6}{3.3}{9.9}{5}{INVALIDATE\_SHADER\_CACHES}
  \lmsg{acp}{ncp}{-5.4}{3.3}{6.6}{6}{SEND\_PCAS\_A, PCAS2\_B}
  \lmsg{acp}{ncp}{-6.2}{3.3}{13.2}{7}{trailing release writes the software GPGet: PB segment consumed}
  \lmsg{acf, dashed}{ncf}{-7.1}{6.6}{13.2}{8}{read the QMD}
  \lmsg{acf}{ncf}{-7.9}{6.6}{9.9}{9}{dispatch CTAs}
  \lmsg{asm}{nsm}{-8.7}{9.9}{13.2}{10}{code, constants, \texttt{*out}}
  \lmsg{acf}{ncf}{-9.5}{6.6}{13.2}{11}{all CTAs done: write the QMD release payload}
  \lmsg{acpu, dashed}{ncpu}{-10.3}{0}{13.2}{12}{poll the completion memory}
\end{tikzpicture}
  \caption{Model of the hardware-side order of a kernel launch; the numbers match the list in \S\ref{sec:6-5-1}. Two independent signals reach the CPU: step 7 (the software GPGet on Blackwell) records that the method stream has been consumed, and step 11 records that the grid has finished. Their relative order is not fixed.}\label{fig:6}
\end{figure}

According to the model of this section, a launch goes through the following twelve steps on the hardware side (Figure~\ref{fig:6}; the numbers match the figure).

\begin{enumerate}
  \item The CPU writes the PB, the GPFIFO entry, GPPut and the doorbell.
  \item The command processor executes the Inline DMA and writes the constant area and the QMD into GPU memory.
  \item WAIT\_\allowbreak{}FOR\_\allowbreak{}IDLE waits for these writes to finish.
  \item The command processor passes the window bases and the local memory settings to the compute front-end.
  \item The command processor invalidates the code and constants cached on the SMs.
  \item SEND\_\allowbreak{}PCAS\_\allowbreak{}A and SEND\_\allowbreak{}SIGNALING\_\allowbreak{}PCAS2\_\allowbreak{}B pass the address of the QMD to the compute front-end and trigger scheduling.
  \item The release at the end of the PB writes the software GPGet, which indicates that this PB segment has been consumed.
  \item The compute front-end reads the QMD.
  \item The compute front-end distributes the CTAs over the SMs according to the grid shape.
  \item The SMs fetch instructions, read the constant banks, execute, and write \code{*out}.
  \item After all CTAs have finished, the compute front-end writes the payload specified in the QMD to the completion memory.
  \item The CPU polls the completion memory.
\end{enumerate}

There is no fixed order between step 7 and steps 8 to 11.

\FloatBarrier
\subsubsection{Completion Check}\label{sec:6-5-2}

PCAS is an asynchronous hand-off: after the address of the QMD has been handed over, the following methods in the PB continue to be consumed and GPGet advances accordingly (on Blackwell this shows as the release at the end of the PB writing the software GPGet). It only indicates that this PB segment has been taken and says nothing about whether the grid has finished.

The completion of the grid is indicated by the release fields in the QMD. They serve the same purpose as the semaphore release command of Section~\ref{sec:5-4}; the difference is who writes and when. This release is not executed in method order: the compute front-end writes the payload of this launch to the completion memory after all CTAs have finished. Once the CPU reads this value by polling, it considers the result readable. The initial value and the increment rule of the payload follow Section~\ref{sec:5-4}.

The order of the two signals is not fixed, so an implementation that reuses the buffers of a submission (the PB segment, the constant area, the QMD) has to take both into account.

\section{Mini Runtime and Experimental Validation}\label{sec:7}

The purpose of Mini Runtime is to demonstrate the technical feasibility of this paper: the most basic functions of a CUDA Runtime can be implemented on the public interface of nvidia.ko alone. It combines the mechanisms of Sections~\ref{sec:4}, \ref{sec:5} and~\ref{sec:6} into an artifact that runs CUDA programs directly; its source code is at \url{https://github.com/DeepGPU/minirt}. This section first presents its structure, its interfaces and several points of its implementation, and then gives experimental results on two generations of GPUs.

Mini Runtime is deliberately small and simple, so that the underlying mechanisms are easy to understand.

\subsection{Overall Structure}\label{sec:7-1}

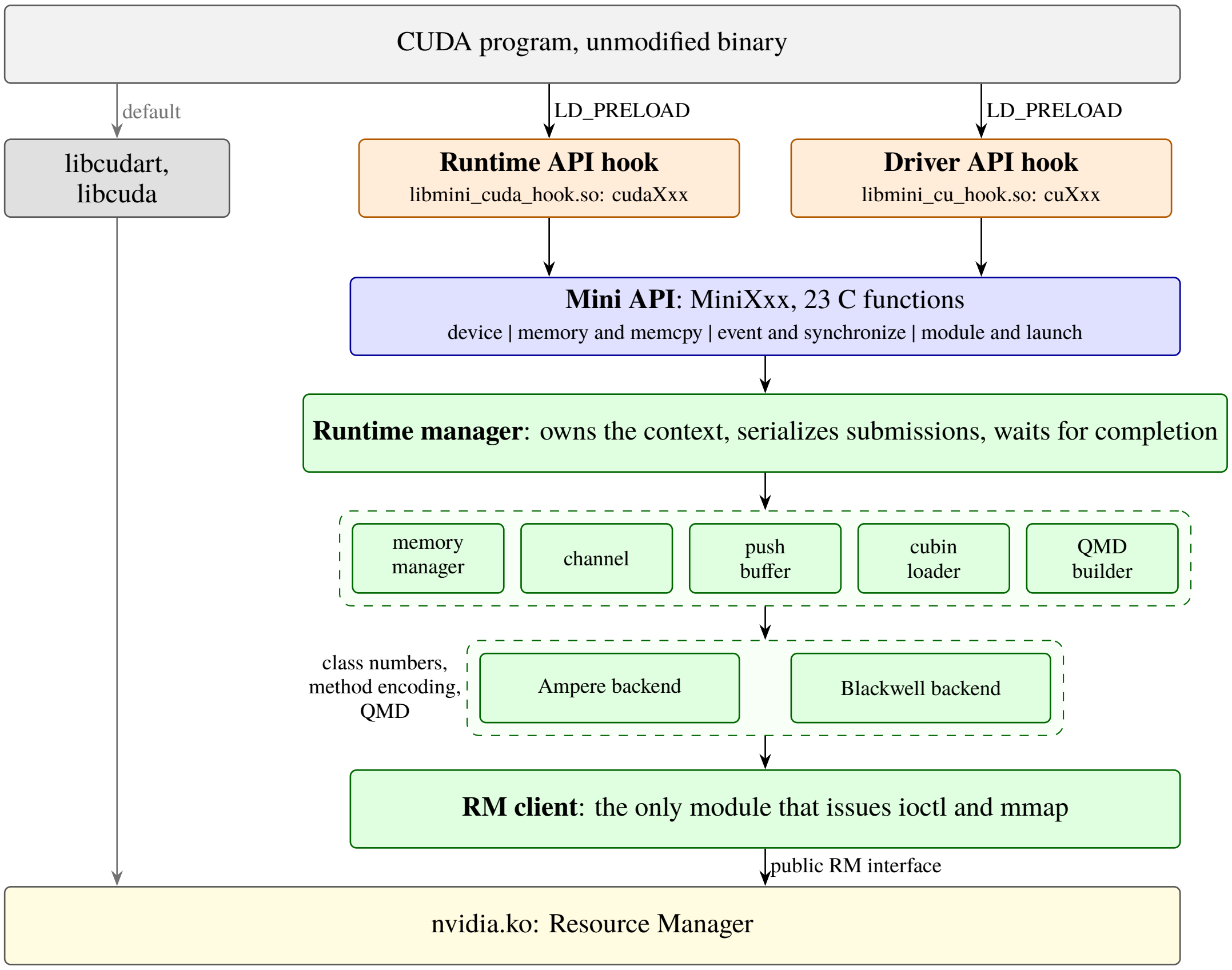
\begin{figure}[H]
  \centering
\begin{tikzpicture}[
    font=\footnotesize, >={Stealth[length=1.8mm]}, line width=0.5pt,
    box/.style={draw=black!65, rounded corners=2pt, align=center, inner sep=3pt,
                minimum height=9mm},
    hook/.style={box, fill=orange!15, draw=orange!70!black, minimum width=44mm},
    api/.style={box, fill=blue!12, draw=blue!60!black, minimum width=96mm},
    core/.style={box, fill=green!12, draw=green!40!black},
    mod/.style={core, minimum width=17.5mm, minimum height=8mm, font=\scriptsize},
    grp/.style={draw=green!40!black, dashed, rounded corners=4pt, inner sep=4pt, fill=green!3},
    lbl/.style={font=\scriptsize, inner sep=1.5pt, align=center},
  ]
  \node[box, fill=black!5, minimum width=136mm] (APP) at (7.4, 0)
    {CUDA program, unmodified binary};

  \node[box, fill=black!12, minimum width=26mm] (LC) at (1.9, -1.55)
    {libcudart,\\libcuda};
  \node[hook] (H1) at (6.9, -1.55)
    {\textbf{Runtime API hook}\\{\scriptsize libmini\_cuda\_hook.so: cudaXxx}};
  \node[hook] (H2) at (11.9, -1.55)
    {\textbf{Driver API hook}\\{\scriptsize libmini\_cu\_hook.so: cuXxx}};
  \draw[->, black!55] (APP.south -| LC) -- node[lbl, right] {default} (LC.north);
  \draw[->] (APP.south -| H1) -- node[lbl, right] {LD\_PRELOAD} (H1.north);
  \draw[->] (APP.south -| H2) -- node[lbl, right] {LD\_PRELOAD} (H2.north);

  \node[api] (API) at (9.4, -3.15)
    {\textbf{Mini API}: MiniXxx, 23 C functions\\
     {\scriptsize device \textbar{} memory and memcpy \textbar{} event and synchronize \textbar{} module and launch}};
  \draw[->] (H1.south) -- (H1.south |- API.north);
  \draw[->] (H2.south) -- (H2.south |- API.north);

  \node[core, minimum width=96mm] (RM) at (9.4, -4.5)
    {\textbf{Runtime manager}: owns the context, serializes submissions, waits for completion};
  \draw[->] (API) -- (RM);

  \node[mod] (M1) at (5.5, -5.95)  {memory\\manager};
  \node[mod] (M2) at (7.45, -5.95) {channel};
  \node[mod] (M3) at (9.4, -5.95)  {push\\buffer};
  \node[mod] (M4) at (11.35, -5.95) {cubin\\loader};
  \node[mod] (M5) at (13.3, -5.95) {QMD\\builder};
  \begin{scope}[on background layer]
    \node[grp, fit=(M1)(M5)] (MODS) {};
  \end{scope}
  \draw[->] (RM.south) -- (RM.south |- MODS.north);

  \node[mod, minimum width=30mm] (B1) at (7.6, -7.45)  {Ampere backend};
  \node[mod, minimum width=30mm] (B2) at (11.2, -7.45) {Blackwell backend};
  \begin{scope}[on background layer]
    \node[grp, fit=(B1)(B2)] (BACK) {};
  \end{scope}
  \node[lbl, anchor=east] at (BACK.west) {class numbers,\\method encoding,\\QMD};
  \draw[->] (MODS.south -| 9.4, 0) -- (9.4, 0 |- BACK.north);

  \node[core, minimum width=96mm] (RC) at (9.4, -8.85) {\textbf{RM client}: the only module that issues ioctl and mmap};
  \draw[->] (9.4, 0 |- BACK.south) -- (RC.north);
  \node[box, fill=yellow!14, minimum width=136mm] (KO) at (7.4, -10.2)
    {nvidia.ko: Resource Manager};
  \draw[->] (RC.south) -- node[lbl, right] {public RM interface} (RC.south |- KO.north);
  \draw[->, black!55] (LC.south) -- (LC.south |- KO.north);
\end{tikzpicture}
  \caption{Structure of Mini Runtime. The same CUDA binary runs on libcuda by default; with \texttt{LD\_PRELOAD}, its cudaXxx or cuXxx calls are caught by a hook library and forwarded to the Mini API. Both paths end at the public RM interface of nvidia.ko.}\label{fig:mini-arch}
\end{figure}

Mini Runtime has three layers, from top to bottom (Figure~\ref{fig:mini-arch}).

\begin{enumerate}
  \item The hook layer. Two shared libraries export symbols with the same names as the CUDA Runtime API (\code{cudaXxx}) and the Driver API (\code{cuXxx}) and forward the calls to the next layer; they contain no mechanism themselves.
  \item The Mini API. A set of 23 C functions of the form \code{MiniXxx}, the only external interface of Mini Runtime. Its semantics are simpler than CUDA's: a single device, a single channel and synchronous execution.
  \item The mechanism layer. For simplicity there is one global context. The runtime manager holds all the state of this context and turns each \code{MiniXxx} call into object initialization, a memory operation or one command submission. Below it are five modules, the memory manager, the channel, the push buffer, the cubin loader and the QMD builder, which correspond to Sections~\ref{sec:4-6}, \ref{sec:5-2}, \ref{sec:5-3}, \ref{sec:6-2} and Sections~\ref{sec:6-3} to~\ref{sec:6-5} respectively. The parts that depend on the hardware generation (class numbers, method encoding, QMD) are isolated in two backends, Ampere and Blackwell. All ioctl and mmap calls are issued by the RM client at the bottom.
\end{enumerate}

\subsection{Attaching to the CUDA Interfaces with Hooks}\label{sec:7-2}

A CUDA program calls functions in libcudart or libcuda through dynamic linking. Mini Runtime neither modifies the program nor replaces these two libraries. Instead it uses \code{LD\_\allowbreak{}PRELOAD} to make the dynamic linker load the hook libraries first: they export symbols with the same names as CUDA, so the program's calls to these functions are resolved to the hook libraries. Each hook function does only three things: it checks the arguments, converts CUDA types and enumerations to those of the Mini API, and calls the corresponding \code{MiniXxx}, converting the return value back to a CUDA error code.

There are two hook libraries, one for each CUDA interface.

\begin{itemize}
  \item The Runtime API hook (\code{libmini\_\allowbreak{}cuda\_\allowbreak{}hook.so}) catches calls such as \code{cudaMalloc}, \code{cudaMemcpy} and \code{cudaEventRecord}, and covers device queries, memory, data copies and events.
  \item The Driver API hook (\code{libmini\_\allowbreak{}cu\_\allowbreak{}hook.so}) catches calls such as \code{cuInit}, \code{cuCtxCreate}, \code{cuModuleLoadData} and \code{cuLaunchKernel}; besides memory and data copies it also covers module loading and kernel launch.
\end{itemize}

This has two advantages. First, the same executable does not have to be recompiled: without \code{LD\_\allowbreak{}PRELOAD} it runs on libcuda, and with it it runs on Mini Runtime. The comparison of results in Section~\ref{sec:7-11} relies on this. Second, the hook layer is separate from the mechanism layer: building the hook libraries does not need the CUDA Toolkit, and supporting a new CUDA call only takes one more forwarding function.

The division of initialization follows the Driver API: \code{cuInit} only creates the client, the device and the subdevice, and it is \code{cuCtxCreate} that calls \code{MiniInit} to create the VA space, the channel and its memory. This differs from the division in Section~\ref{sec:4-4}, but it satisfies the dependency order between the objects just the same.

\subsection{Supported APIs}\label{sec:7-3}

The table below lists the CUDA calls supported by the two hook libraries: the left column is the call caught by the hook library, and the right column is the Mini API it is forwarded to.

\begingroup\small
\begin{xltabular}{\linewidth}{@{}>{\hsize=1.12\hsize\raggedright\arraybackslash}X>{\hsize=0.88\hsize\raggedright\arraybackslash}X@{}}
\toprule
\textbf{CUDA call} & \textbf{Forwarded to} \\
\midrule
\endhead
\bottomrule
\endfoot
\multicolumn{2}{@{}l}{\textit{Runtime API hook}} \\
\code{cudaGetDeviceCount}, \code{cudaGetDevice}, \code{cudaSetDevice} & \code{MiniGetDeviceCount}, \code{MiniGetDevice}, \code{MiniSetDevice} \\
\code{cudaMalloc}, \code{cudaFree} & \code{MiniMalloc}, \code{MiniFree} \\
\code{cudaMemcpy}, \code{cudaMemset} & \code{MiniMemcpy}, \code{MiniMemset} \\
\code{cudaEventCreate}, \code{cudaEventDestroy}, \code{cudaEventRecord}, \code{cudaEventQuery}, \code{cudaEventSynchronize} & \code{MiniEventCreate}, \code{MiniEventDestroy}, \code{MiniEventRecord}, \code{MiniEventQuery}, \code{MiniEventSynchronize} \\
\code{cudaDeviceSynchronize}, \code{cudaDeviceReset} & \code{MiniDeviceSynchronize}, \code{MiniShutdown} \\
\midrule
\multicolumn{2}{@{}l}{\textit{Driver API hook}} \\
\code{cuInit}, \code{cuDeviceGetCount}, \code{cuDeviceGetName} & \code{MiniGetDeviceCount}, \code{MiniGetDeviceName} \\
\code{cuCtxCreate}, \code{cuCtxDestroy}, \code{cuCtxSynchronize} & \code{MiniInit}, \code{MiniShutdown}, \code{MiniDeviceSynchronize} \\
\code{cuMemAlloc}, \code{cuMemFree} & \code{MiniMalloc}, \code{MiniFree} \\
\code{cuMemAllocHost}, \code{cuMemFreeHost} & \code{MiniMallocHost}, \code{MiniFreeHost} \\
\code{cuMemcpyHtoD}, \code{cuMemcpyDtoH} & \code{MiniMemcpy} \\
\code{cuModuleLoadData}, \code{cuModuleUnload}, \code{cuModuleGetFunction}, \code{cuModuleGetGlobal} & \code{MiniModuleLoadData}, \code{MiniModuleUnload}, \code{MiniModuleGetFunction}, \code{MiniModuleGetGlobal} \\
\code{cuLaunchKernel} & \code{MiniLaunchKernel} \\
\end{xltabular}
\endgroup

The supported range has three restrictions. First, only synchronous semantics and the default stream are supported: asynchronous Runtime API calls with a stream argument (\code{cudaMemcpyAsync} and the like), \code{cudaEventRecord} on a non-default stream and \code{cudaEventElapsedTime} return ``not supported'' in the hook layer. Second, kernel launch is available only through the Driver API hook and only on Blackwell (Section~\ref{sec:7-13}). Third, only a single device is supported.

\subsection{Initialization and Submission}\label{sec:7-4}

Initialization is done in one pass, following the dependencies between the objects: create the client, the device, the subdevice and the VA space; query the list of classes supported by the device to select the architecture backend; obtain the SM version and topology with \code{GR\_\allowbreak{}GET\_\allowbreak{}INFO}; allocate the GPFIFO, USERD, the pushbuffer, the completion memory and the error notifier; create the TSG, the channel and the engine objects; obtain the work submit token; map the usermode region; and finally schedule the channel. The local memory backing is needed only for kernel launch and is allocated lazily before the first launch. Every ioctl is checked for both the return value of the system call and the RM status. On release, objects are reclaimed in reverse dependency order: engines, channel, TSG, memory, VA space, device. The submission path afterwards never calls RM.

Commands are first encoded by the push buffer module, which offers interfaces for the two kinds of method header, incrementing and non-incrementing, and handles the method address, COUNT and SUBCH uniformly. On submission, the channel module first checks that the ring has a free slot (one slot is kept free to distinguish full from empty, and an error is returned when the ring is full), copies the commands into the pushbuffer, writes a GPFIFO entry at the current tail, updates GPPut in USERD and writes the token to the doorbell. The current implementation uses the same segment at the start of the pushbuffer for every submission, so the next submission is issued only after the previous one has completed.

On Blackwell, the public USERD layout has no GPGet field (Section~\ref{sec:5-3}), and we found no public way for the CPU to read the consumption progress of PBDMA directly. The implementation therefore appends a semaphore release to the end of every PB segment, whose payload is the value of GPPut after this submission and whose target is a dedicated piece of pinned host memory. The CPU treats the value in this memory as a software GPGet and uses it to decide whether the ring is full.

\subsection{Command Encoding: Semaphores and Data Copies}\label{sec:7-5}

This section gives the encoding of the three kinds of commands used by Mini Runtime: semaphore release, Inline DMA and Copy Engine copy.

\subsubsection{Semaphores and Basic Events}\label{sec:7-5-1}

The PB layout of a one-word 32-bit semaphore release is the same on both hardware generations; only the channel class that the methods belong to differs (C56F on Ampere, CA6F on Blackwell). Timestamp mode is enabled by the RELEASE\_TIMESTAMP bit of \code{SEM\_\allowbreak{}EXECUTE}. The layout is as follows.

\begingroup\small
\begin{longtable}{@{}ll@{}}
\toprule
\textbf{Word} & \textbf{Contents} \\
\midrule
\endhead
\bottomrule
\endfoot
0 & incrementing header, count=5, method=\code{SEM\_\allowbreak{}ADDR\_\allowbreak{}LO} \\
1 & semaphore GPU VA low \\
2 & semaphore GPU VA high \\
3 & payload low \\
4 & payload high, 0 in 32-bit mode \\
5 & \code{SEM\_\allowbreak{}EXECUTE}, operation=\code{RELEASE} \\
\end{longtable}
\endgroup

Mini Runtime implements an event record as a release submitted in order, and event query/synchronize as a check of the host-visible payload or timestamp. It currently covers only the basic semantics on a single channel and does not claim to cover the complete cross-stream event policy of cudart.

\subsubsection{Two Paths for Memcpy}\label{sec:7-5-2}

Mini Runtime implements two kinds of memcpy paths: Inline DMA and the Copy Engine. They share the same channel submission basis but differ in where the data come from.

\begingroup\footnotesize
\begin{xltabular}{\linewidth}{@{}l>{\hsize=1.05\hsize\raggedright\arraybackslash}Xl>{\hsize=0.95\hsize\raggedright\arraybackslash}Xl@{}}
\toprule
\textbf{Path} & \textbf{Data source} & \textbf{Executing class} & \textbf{Address requirement} & \textbf{Typical use} \\
\midrule
\endhead
\bottomrule
\endfoot
Inline DMA H2D & payload words carried in the PB & compute class & destination GPU VA only & small data \\
CE H2D & GPU VA of pinned system memory & Copy Engine (C7B5 on Ampere) & source and destination both have GPU VAs & regular or large copies \\
CE D2D & GPU VA of GPU memory & Copy Engine (C7B5 on Ampere) & source and destination both have GPU VAs & on-device copies \\
\end{xltabular}
\endgroup

Inline DMA places the data to be copied directly in the pushbuffer, where they are sent along with the commands and written to the destination GPU VA by the compute engine. It therefore only requires the destination address to be mapped into the VA Space of the channel, and suits small pieces of data. The Copy Engine reads the data from a source GPU VA and requires both the source and the destination to be mapped into the same VA Space.

CE H2D and D2D use the same copy commands: the PBs of the two kinds of copy differ only in the source GPU VA, and the method sequence and the flag bits are identical. This gives a rule: on the paths covered in this paper, H2D has no separate ``direction opcode''; the direction comes from the memory backing behind the two GPU VAs. When the source maps pinned system memory and the destination maps GPU memory, the copy behaves as H2D; when both ends are GPU memory, it behaves as D2D.

An ordinary host buffer must therefore first be registered as a pinned system-memory object and then mapped into the VA Space of the channel with \code{RM\_\allowbreak{}MAP\_\allowbreak{}MEMORY\_\allowbreak{}DMA} before it can be used as the source address of the Copy Engine. The memory handle obtained by registration, the VA range and the final GPU VA are three different states (Section~\ref{sec:4-6}).

\subsubsection{Inline DMA H2D}\label{sec:7-5-3}

An Inline DMA packet binds the compute class, sets \code{OFFSET\_\allowbreak{}OUT\_\allowbreak{}UPPER/\allowbreak{}LOWER}, \code{LINE\_\allowbreak{}LENGTH\_\allowbreak{}IN}, \code{LINE\_\allowbreak{}COUNT} and \code{LAUNCH\_\allowbreak{}DMA}, and then carries the payload with a non-incrementing \code{LOAD\_\allowbreak{}INLINE\_\allowbreak{}DATA}. The validation sequence appends a semaphore release after the packet: the CPU first waits for the semaphore and then checks the CPU mapping of the destination GPU memory. Only when both the completion and the contents match is it shown that the address, the length, the payload and the order are all correct.

\subsubsection{Copy Engine H2D and D2D}\label{sec:7-5-4}

A single-segment one-dimensional C7B5 copy uses the following methods.

\begingroup\small
\begin{xltabular}{\linewidth}{@{}>{\hsize=0.99\hsize\raggedright\arraybackslash}X>{\hsize=1.01\hsize\raggedright\arraybackslash}X@{}}
\toprule
\textbf{Method} & \textbf{Purpose} \\
\midrule
\endhead
\bottomrule
\endfoot
\code{SET\_\allowbreak{}OBJECT} & binds the C7B5 Copy Engine \\
\code{OFFSET\_\allowbreak{}IN\_\allowbreak{}UPPER/\allowbreak{}LOWER} & sets the source GPU VA \\
\code{OFFSET\_\allowbreak{}OUT\_\allowbreak{}UPPER/\allowbreak{}LOWER} & sets the destination GPU VA \\
\code{LINE\_\allowbreak{}LENGTH\_\allowbreak{}IN} & sets the byte count \\
\code{LAUNCH\_\allowbreak{}DMA} & starts the copy in pitch, single-line mode \\
\code{SET\_\allowbreak{}SEMAPHORE\_\allowbreak{}A/\allowbreak{}B/\allowbreak{}PAYLOAD} & sets the completion address and payload \\
\code{LAUNCH\_\allowbreak{}DMA} & transfers no data; only releases a one-word semaphore \\
\end{xltabular}
\endgroup

The length of a single copy is given by \code{LINE\_\allowbreak{}LENGTH\_\allowbreak{}IN}; the 128 KiB of our experiment needs only one copy packet. The copy and the completion are in the same CE order, and this PB segment is 17 words (68 bytes). D2D reuses the same builder; only the backing type of the source GPU VA differs.

To register a host buffer, the implementation creates a pinned system-memory object with \code{NV\_\allowbreak{}ESC\_\allowbreak{}RM\_\allowbreak{}ALLOC\_\allowbreak{}MEMORY} and \code{NV01\_\allowbreak{}MEMORY\_\allowbreak{}SYSTEM\_\allowbreak{}OS\_\allowbreak{}DESCRIPTOR}, and then calls \code{RM\_\allowbreak{}MAP\_\allowbreak{}MEMORY\_\allowbreak{}DMA} to place it into the VA Space of the channel. In non-fixed-offset mode \code{dmaOffset} is an output and should be initialized to 0; mistakenly passing the base of the VA range as an input yields \code{NV\_\allowbreak{}ERR\_\allowbreak{}INVALID\_\allowbreak{}OFFSET}. This failure is further evidence, from the implementation side, that the VA-range handle, the backing memory and the final GPU VA are different states.

\subsection{Two Components for Kernel Launch}\label{sec:7-6}

To launch kernels, Mini Runtime adds only two components on top of the submission path, corresponding to the first and the second half of Section~\ref{sec:6}.

\begin{itemize}
  \item The cubin loader parses the cubin when a module is loaded and extracts the information needed to launch a kernel: the code, the parameter layout, the register count and the global variables (Section~\ref{sec:6-2}).
  \item The QMD builder, at every launch, turns the call arguments and the information extracted by the cubin loader into the contents of the constant banks and the QMD (Sections~\ref{sec:6-3} and~\ref{sec:6-4}).
\end{itemize}

Both components only process data on the CPU and never access the GPU directly: memory allocation, upload and the submission of the launch sequence are done by the runtime manager through the existing mechanisms (Section~\ref{sec:6-5}). They can therefore be tested on their own, without a GPU.

\subsection{Error Handling and Debugging}\label{sec:7-7}

Every \code{MiniXxx} call of Mini Runtime returns an error code and does not hang on failure. When waiting for completion, the polling by the CPU has a timeout (currently 5 seconds): if the GPU side does not write back the expected payload, the call returns a timeout error instead of waiting forever.

A timeout alone is not enough to locate a problem. The implementation therefore registers an error notifier for the channel when it is created (\code{hObjectError} in Section~\ref{sec:5-2}). When the channel faults, RM writes an error record into this memory, with a status word and fields of error information. The error notifier is mapped on the CPU side as well, so a program can clear it before a submission and read the record after a failed wait. This distinguishes ``the command was not executed'' from ``the command failed during execution'', and identifies the kind of error (for example, an access to an unmapped address). Our test programs print this record on the failure path, and most encoding errors during development were located this way. The Mini Runtime library itself currently only registers the notifier and does not parse the record automatically.

\subsection{Adapting to Hardware Generations and KMD Versions}\label{sec:7-8}

Mini Runtime runs on two generations of GPUs: RTX 3060 (Ampere) and RTX 5060 (Blackwell). Within the scope of this paper, the object dependencies, the three identities of memory and the GPFIFO and doorbell protocol are the same on both generations. What changes is the five items in the table below; the implementation isolates the first four in the architecture backends (Figure~\ref{fig:mini-arch}), and the remaining code paths are shared.

\begingroup\small
\begin{xltabular}{\linewidth}{@{}>{\hsize=0.39\hsize\raggedright\arraybackslash}X>{\hsize=0.80\hsize\raggedright\arraybackslash}X>{\hsize=0.97\hsize\raggedright\arraybackslash}X>{\hsize=1.85\hsize\raggedright\arraybackslash}X@{}}
\toprule
\textbf{Difference} & \textbf{Ampere (RTX 3060)} & \textbf{Blackwell (RTX 5060)} & \textbf{Handling in the implementation} \\
\midrule
\endhead
\bottomrule
\endfoot
engine and channel class numbers & AMPERE\_\allowbreak{}COMPUTE\_\allowbreak{}B (C7C0), AMPERE\_\allowbreak{}DMA\_\allowbreak{}COPY\_\allowbreak{}B (C7B5), AMPERE\_\allowbreak{}CHANNEL\_\allowbreak{}GPFIFO\_\allowbreak{}A (C56F) & BLACKWELL\_\allowbreak{}COMPUTE\_\allowbreak{}B (CEC0), BLACKWELL\_\allowbreak{}DMA\_\allowbreak{}COPY\_\allowbreak{}B (CAB5), BLACKWELL\_\allowbreak{}CHANNEL\_\allowbreak{}GPFIFO\_\allowbreak{}B (CA6F) & GPU\_\allowbreak{}GET\_\allowbreak{}CLASSLIST\_\allowbreak{}V2 at initialization; the compute class in the list selects the backend, which tries \_\allowbreak{}B and then \_\allowbreak{}A when allocating objects \\
method set & encoded per the Ampere class headers & encoded per the Blackwell class headers & the PB builder handles only header, COUNT and SUBCH; method offsets come from each backend's class headers \\
USERD layout & has GP\_\allowbreak{}GET; CPU can read PBDMA progress & only GP\_\allowbreak{}PUT, no GP\_\allowbreak{}GET & the submitter abstracts the source of GPGet: hardware write-back on Ampere, a software GPGet kept by a semaphore at the end of each PB on Blackwell (\S\ref{sec:7-4}) \\
QMD version & kernel launch not implemented & QMD 5.0 (96 words) & QMD construction is isolated in a Blackwell-only module; SASS\_\allowbreak{}VERSION is derived from the RM-reported SM version, not from architecture names \\
KMD ABI version & 570.195.03: schedule params are 2 bytes (bEnable, bSkipSubmit) & 595.84: schedule params are 3 bytes (adds bSkipEnable), matching the 595 header & parameter layouts come from the SDK headers of the running driver version, not from the latest header (\S\ref{sec:7-8-1}) \\
\end{xltabular}
\endgroup

The architecture is selected once, at initialization, and the mechanism layer makes no further distinction between the two generations. The submission and memcpy results of Section~\ref{sec:7-10} come from Ampere, and the kernel path of Section~\ref{sec:7-11} goes through the same two data paths on Blackwell (the constant area, the QMD and the bias are uploaded with Inline DMA, and the result is read back through the Copy Engine); both share the same memory manager, channel context and submitter.

\subsubsection{The ABI of nvidia.ko Changes Substantially}\label{sec:7-8-1}

The ioctl interface of RM has no ABI that is stable across versions: the parameter structures of control commands change with the driver version, and user space must build its parameters for the version of the running nvidia.ko. Comparing the two versions used in this paper shows the scale of the changes: 570.195.03 has 539 public SDK headers, of which 514 still exist in 595.84; among these 514, the contents of 115 have changed (not counting copyright lines), and the other 25 have been removed.

One concrete case we ran into is the parameters of GPFIFO schedule. In 570.195.03 the structure has two \code{NvBool} fields (\code{bEnable}, \code{bSkipSubmit}); 595.84 adds \code{bSkipEnable}, making three fields, while the name of the structure stays the same. Parameters built from the 595 header and passed to the nvidia.ko of 570.195.03 are rejected with \code{NV\_\allowbreak{}ERR\_\allowbreak{}INVALID\_\allowbreak{}ARGUMENT} because the size does not match. With the two-field layout of 570 the schedule succeeds, and 595.84 in turn needs the three-field layout.

Two conclusions for implementations follow. First, an identical structure name in the headers does not guarantee that the parameter layout matches the running driver. Mini Runtime therefore keeps one copy of the SDK headers per driver version and selects, at build time, the copy that matches the target driver. Second, when the driver version changes, what fails first is usually a control command in the object set-up phase, not command submission itself.

\subsection{Experimental Environment and Evaluation Questions}\label{sec:7-9}

The experiments use two machines. The channel submission and memcpy paths were run on an NVIDIA GeForce RTX 3060 12 GB (GA106/Ampere) with driver version 570.195.03 and Linux kernel 6.8.0-124-generic. The kernel launch path was run on an NVIDIA GeForce RTX 5060 (Blackwell, sm\_\allowbreak{}120) with nvidia.ko 595.84; the libcuda used for comparison is 595.99.02, and the cubin was compiled with NVRTC 12.8.93. The evaluation answers two questions: can a Mini Runtime implemented according to the rules of Sections~\ref{sec:4} to~\ref{sec:6} perform command submission, data copies and kernel launch on real GPUs (Sections~\ref{sec:7-10} and~\ref{sec:7-11}); and are the results of the kernel path really produced by Mini Runtime rather than by falling back to libcuda (the isolation level in Section~\ref{sec:7-11}).

\subsection{Results: Submission and Data Copies}\label{sec:7-10}

The two packet/layout tests of \code{rm\_\allowbreak{}channel\_\allowbreak{}semaphore\_\allowbreak{}test} pass. After the 2-byte schedule ABI was corrected, the client, device, subdevice, VA space, TSG, memory, channel, engines, token, usermode mapping and schedule all succeed, and the three data paths complete in the same process on the same channel.

Inline H2D writes four known words (16 bytes) into GPU memory along with the PB; the semaphore reaches \code{0xdead0001}, GPGet reaches 1, and all four destination words match. CE H2D uses a 128 KiB page-aligned host buffer; after the OS descriptor registration and the GPU mapping succeed, the 17-word C7B5 PB completes the copy, the semaphore reaches \code{0xdead0002}, GPGet advances from 1 to 2, and all 32768 destination words match. CE D2D then copies 16 bytes, and again both the completion and the destination contents match. The complete sequence was run three times in a row and exited with status 0 each time. The table below summarizes the checks of this section; the summary table in Section~\ref{sec:7-11} uses the same format.

\begingroup\small
\begin{xltabular}{\linewidth}{@{}>{\hsize=0.75\hsize\raggedright\arraybackslash}Xl>{\hsize=1.25\hsize\raggedright\arraybackslash}X@{}}
\toprule
\textbf{Check} & \textbf{Result} & \textbf{Conclusion supported} \\
\midrule
\endhead
\bottomrule
\endfoot
Semaphore unit test & 2/2 pass & packet and timestamp layouts are correct \\
Pure-RM initialization & pass & objects, mappings, schedule and the doorbell path can be established \\
Inline DMA H2D & 16 bytes, pass & data carried in the PB reaches the destination GPU VA \\
Copy Engine H2D & 128 KiB, pass & pinned system memory is copied to GPU memory through GPU VAs \\
Copy Engine D2D & 16 bytes, pass & the same CE method sequence copies between GPU memory buffers \\
\end{xltabular}
\endgroup

\subsection{Results: Kernel Launch}\label{sec:7-11}

The program under test is a CUDA program that calls only the Driver API. It loads \code{add\_\allowbreak{}scalar} from the beginning of Section~\ref{sec:6}, writes the global variable bias, launches the kernel and reads back the result. Listing~\ref{lst:cu-add} shows its API calls, with error checks omitted. The same binary runs on libcuda when executed directly and on Mini Runtime when \code{LD\_\allowbreak{}PRELOAD} is set; the program itself needs no modification or recompilation.

\begin{lstlisting}[language=C++, caption={Driver API calls of the test program (error checks omitted)}, label={lst:cu-add}]
// initialization and device
cuInit(0);
cuDeviceGetCount(&device_count);
cuDeviceGet(&device, 0);
cuDeviceGetName(device_name, sizeof(device_name), device);
cuCtxCreate(&context, 0, device);

// load the cubin and look up the kernel
cuModuleLoadData(&module, cubin.data());
cuModuleGetFunction(&function, module, "add_scalar");

// set the device global that the kernel adds
cuModuleGetGlobal(&bias_pointer, &bias_bytes, module, "g_add_scalar_bias");
cuMemcpyHtoD(bias_pointer, &bias, sizeof(bias));

// allocate the output and fill it with a sentinel (-1)
cuMemAlloc(&output, sizeof(int));
cuMemcpyHtoD(output, &sentinel, sizeof(sentinel));

// launch: grid 1x1x1, block 1x1x1, parameters a, b, output
void* parameters[] = {&argument_a, &argument_b, &output};
cuLaunchKernel(function, 1, 1, 1, 1, 1, 1, 0, nullptr, parameters, nullptr);
cuCtxSynchronize();

// read back the result; expected a + b + bias
cuMemcpyDtoH(&result, output, sizeof(result));

// clean up
cuMemFree(output);
cuModuleUnload(module);
cuCtxDestroy(context);
\end{lstlisting}

The kernel path is checked on the RTX 5060 at four independent levels.

Unit level: \code{cubin\_\allowbreak{}loader\_\allowbreak{}test} takes the output of an offline generator (ELF parsing plus \code{cuobjdump}) as the reference and asserts every item of the run-time cubin parser against it: code length 0x200, 10 registers, 0 barriers, total parameter size 0x10 and cbank offset 0x380, the offsets and sizes of the three parameters, the initial value 5 of the global variable, constant bank number 4 with size 8 and one relocation at offset 0. All agree.

Comparison level: the same CUDA program and the same sm\_\allowbreak{}120 cubin are run with 8 sets of inputs, once on libcuda and once on Mini Runtime through \code{LD\_\allowbreak{}PRELOAD}. The bias is written to the global variable area with \code{cuModuleGetGlobal} and \code{cuMemcpyHtoD}. On both paths, out equals a + b + bias:

\begingroup\small
\begin{longtable}{@{}lll@{}}
\toprule
\textbf{a, b, bias} & \textbf{libcuda} & \textbf{Mini Runtime} \\
\midrule
\endhead
\bottomrule
\endfoot
3, 4, 5 & 12 & 12 \\
-7, 2, 5 & 0 & 0 \\
0, 0, 0 & 0 & 0 \\
19, -4, -8 & 7 & 7 \\
123456, 654321, 17 & 777794 & 777794 \\
100, -200, 300 & 200 & 200 \\
2147483637, 4, 5 & 2147483646 & 2147483646 \\
-2147483638, -4, -5 & -2147483647 & -2147483647 \\
\end{longtable}
\endgroup

Isolation level: matching results only show that the computation is right, not who performed it. We compare the system call profiles of the two paths with strace. The libcuda path opens \code{/\allowbreak{}dev/\allowbreak{}nvidia0} 14 times, \code{/\allowbreak{}dev/\allowbreak{}nvidiactl} 25 times and \code{/\allowbreak{}dev/\allowbreak{}nvidia-uvm} twice, and issues 588 ioctls in total. The Mini Runtime path opens each of the first two once, does not open the UVM device, and issues 147 ioctls in total. The two paths can be told apart at the system call level, and the hook path does not fall back to libcuda.

Reproducibility level: recompiling \code{add\_\allowbreak{}scalar.cu} with NVRTC 12.8.93 yields a cubin whose SHA-256 is identical to that of the cubin in the repository; running the Mini Runtime path again with the newly compiled cubin still gives correct results. The whole chain, from the \code{.cu} source through the cubin, run-time loading and the QMD to the GPU result, is reproducible.

In addition, the same kernel was launched 8 times in a row: the payload of the QMD release semaphore increases from 0xadd00001 to 0xadd00008, and the software GPGet reaches 8 in step with GPPut. The constant area and the QMD buffer are rewritten and reused repeatedly without the results changing; with the WAIT\_\allowbreak{}FOR\_\allowbreak{}IDLE and INVALIDATE\_\allowbreak{}SHADER\_\allowbreak{}CACHES of Section~\ref{sec:6-5} in place, no cache pollution was observed. We did not run a control experiment without these two methods and do not claim on this basis that they are required. The table below summarizes the checks of the kernel path.

\begingroup\small
\begin{xltabular}{\linewidth}{@{}>{\hsize=0.84\hsize\raggedright\arraybackslash}X>{\hsize=0.94\hsize\raggedright\arraybackslash}X>{\hsize=1.22\hsize\raggedright\arraybackslash}X@{}}
\toprule
\textbf{Check} & \textbf{Result} & \textbf{Conclusion supported} \\
\midrule
\endhead
\bottomrule
\endfoot
cubin parser unit test & all assertions pass & runtime parsing matches offline generation \\
libcuda vs.\ Mini Runtime & 8/8 inputs match & the cubin layout, QMD 5.0 fields, launch sequence and completion check used here suffice for this kernel \\
Syscall profile & 147 vs.\ 588 ioctls, 0 vs.\ 2 UVM opens & results come from Mini Runtime, with no fallback to libcuda \\
NVRTC rebuild & identical cubin SHA-256, correct results & reproducible from source to result \\
Repeated submission & 8 times, payload 0xadd00001 to 0xadd00008 & no cache pollution observed under buffer reuse (no ablation) \\
\end{xltabular}
\endgroup

\subsection{Performance Comparison with libcuda}\label{sec:7-12}

The goal of Mini Runtime is to make the mechanisms clear, not to pursue performance. Measuring it side by side with libcuda nevertheless shows where the overhead of a minimal submission protocol differs from that of a complete runtime. All measurements in this section were taken on an RTX 5060 Laptop (driver 595.84, libcuda 595.84) with the same executable, which calls only the Driver API: run directly it uses libcuda, and with \code{LD\_\allowbreak{}PRELOAD} it uses Mini Runtime. Both runtimes execute the same application code, and the start and end points of timing are always at Driver API call boundaries; each subsection states which two calls they are.

\subsubsection{Data Copies}\label{sec:7-12-1}

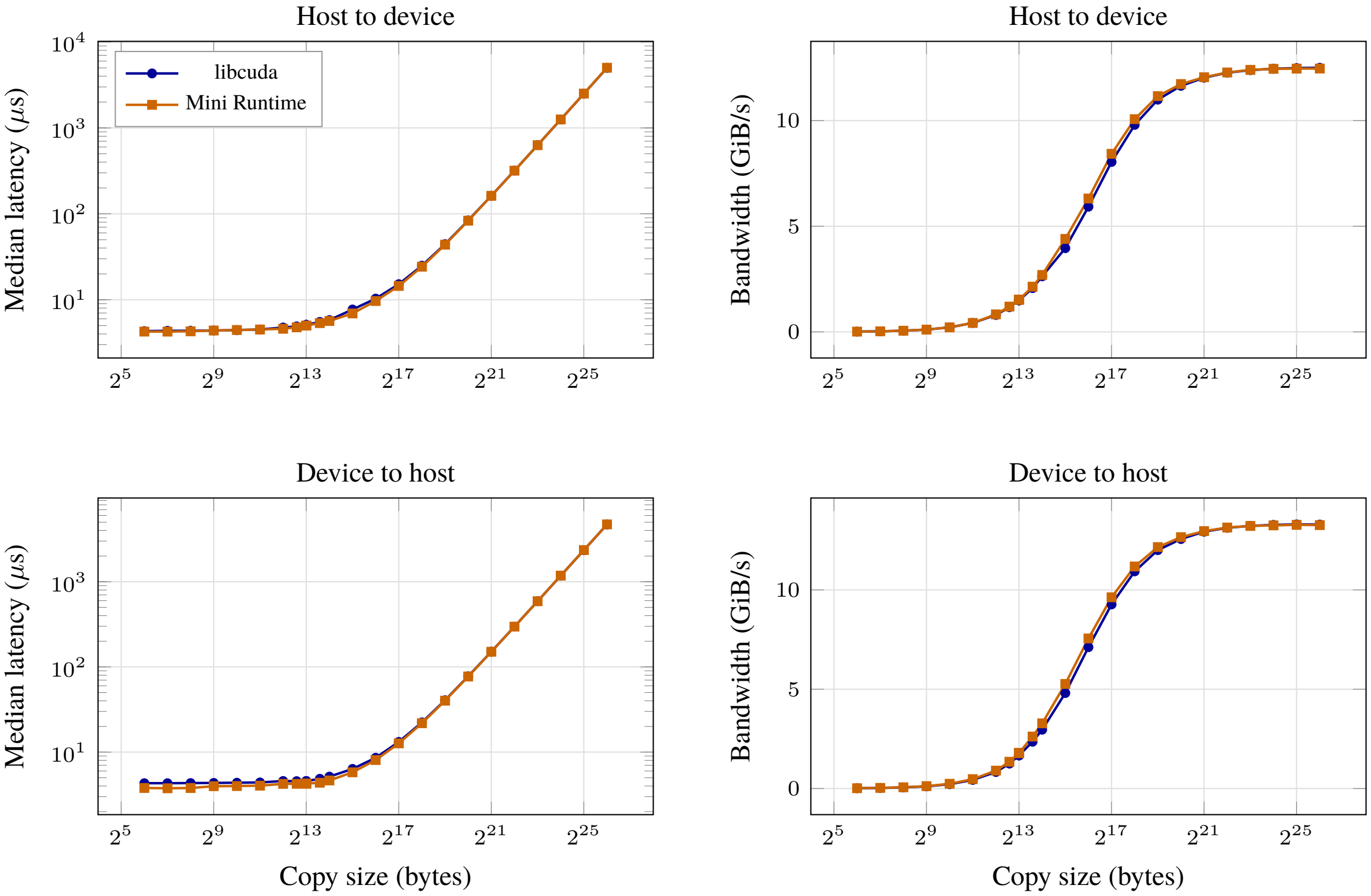
\begin{figure}[H]
  \centering
\begin{tikzpicture}
  \begin{groupplot}[
      group style={group size=2 by 2, horizontal sep=18mm, vertical sep=16mm},
      width=0.48\linewidth, height=52mm,
      xmode=log, log basis x=2,
      grid=major, grid style={black!12},
      tick label style={font=\scriptsize}, label style={font=\footnotesize},
      title style={font=\footnotesize, yshift=-1.5mm},
      legend style={font=\scriptsize, draw=black!40, at={(0.03,0.97)}, anchor=north west},
      every axis plot/.append style={line width=0.8pt, mark size=1.2pt},
    ]
    \nextgroupplot[ymode=log, ylabel={Median latency ($\mu$s)}, title={Host to device}]
      \addplot[blue!60!black, mark=*] table[col sep=comma, x=size_bytes, y=median_us] {data/memcpy_h2d_cudapinned.csv};
      \addlegendentry{libcuda}
      \addplot[orange!80!black, mark=square*] table[col sep=comma, x=size_bytes, y=median_us] {data/memcpy_h2d_minipinned.csv};
      \addlegendentry{Mini Runtime}
    \nextgroupplot[ylabel={Bandwidth (GiB/s)}, title={Host to device}]
      \addplot[blue!60!black, mark=*] table[col sep=comma, x=size_bytes, y=gib_per_s] {data/memcpy_h2d_cudapinned.csv};
      \addplot[orange!80!black, mark=square*] table[col sep=comma, x=size_bytes, y=gib_per_s] {data/memcpy_h2d_minipinned.csv};
    \nextgroupplot[ymode=log, xlabel={Copy size (bytes)}, ylabel={Median latency ($\mu$s)}, title={Device to host}]
      \addplot[blue!60!black, mark=*] table[col sep=comma, x=size_bytes, y=median_us] {data/memcpy_d2h_cudapinned.csv};
      \addplot[orange!80!black, mark=square*] table[col sep=comma, x=size_bytes, y=median_us] {data/memcpy_d2h_minipinned.csv};
    \nextgroupplot[xlabel={Copy size (bytes)}, ylabel={Bandwidth (GiB/s)}, title={Device to host}]
      \addplot[blue!60!black, mark=*] table[col sep=comma, x=size_bytes, y=gib_per_s] {data/memcpy_d2h_cudapinned.csv};
      \addplot[orange!80!black, mark=square*] table[col sep=comma, x=size_bytes, y=gib_per_s] {data/memcpy_d2h_minipinned.csv};
  \end{groupplot}
\end{tikzpicture}
  \caption{Copy latency (left) and bandwidth (right) against copy size, for libcuda and Mini Runtime. Host memory is registered (pinned) on both, so the Copy Engine transfers it directly.}\label{fig:bench-memcpy}
\end{figure}

Figure~\ref{fig:bench-memcpy} shows how copy latency and bandwidth vary with the data size (64 bytes to 64 MiB) in the two directions, H2D and D2H. Both runtimes use registered memory on the host side (\code{cuMemAllocHost}). Such memory is already mapped into the GPU address space, so the Copy Engine reads and writes it directly and the CPU does not move any data. What is compared is therefore the overhead of the two runtimes in submitting a copy command and waiting for its completion, and how fully each of them uses the transfer capacity of the hardware. Timing is done on the application side and measures the time between two API calls: for H2D, from just before the call to \code{cuMemcpyHtoD} until the following \code{cuCtxSynchronize} returns; for D2H, from just before the call to \code{cuMemcpyDtoH} until it returns (this call is itself synchronous). Each size is repeated 30 to 2000 times and the median is taken.

The two curves almost coincide over the whole range.

\begin{itemize}
  \item For small sizes (up to 16 KiB) the comparison is between fixed overheads, and both are between 4 and 6 microseconds. For a 64-byte H2D copy, libcuda and Mini Runtime both take 4.3 microseconds; for D2H they take 4.3 and 3.8 microseconds respectively. In this range the latency hardly varies with the size; the cost of one submission plus one wait for completion is of this order, of which the hardware accounts for about 3.5 microseconds from receiving the doorbell to writing back the completion signal.
  \item Between 64 KiB and 128 KiB Mini Runtime is 4\% to 7\% faster; for example, a 64 KiB H2D copy takes 9.7 microseconds, against 10.4 microseconds for libcuda.
  \item From 1 MiB upwards the two differ by less than 1\%. At 64 MiB, libcuda reaches 12.50 and 13.29 GiB/s for H2D and D2H, and Mini Runtime 12.46 and 13.26 GiB/s.
\end{itemize}

These results show that Copy Engine commands submitted through the public interface alone use the transfer capacity of the hardware to the same degree as libcuda. For ordinary pageable memory, a runtime additionally has to copy the data into a registered staging buffer first; this cost depends on the memory copy done by the CPU and is not part of the comparison in this section.

This result was obtained after two implementation details had been corrected. The initial measurements showed a gap at each end.

\begin{itemize}
  \item At the large end, the bandwidth was 2\% to 8\% below libcuda, because of the way of waiting. Mini Runtime waits for completion by polling the completion memory (Section~\ref{sec:5-4}). Initially it spun for a fixed 1000 iterations and then slept for 1 microsecond per round, but one sleep actually lasts until the next timer period, some tens of microseconds. Copies of 4 MiB and more take longer than the spinning phase, so every wait gained tens of microseconds for nothing. After the limit of the spinning phase was changed from a fixed count to a fixed duration, this gap disappeared.
  \item At the small end, the fixed overhead was about 1 microsecond above libcuda, because of how commands were built and submitted. Timing the individual phases showed that the CPU spent about 1.4 microseconds before writing the doorbell: command words were appended one by one to a dynamic array, which reallocated memory repeatedly, and at submission the whole command sequence was copied once more in order to append the release for the software GPGet at its end. After switching to a fixed-capacity buffer without heap allocation and writing both parts directly into the pushbuffer, this 1 microsecond disappeared as well.
\end{itemize}

Neither has anything to do with the hardware or the submission protocol. They show that, at a scale where one operation takes only a few microseconds, the waiting policy and the memory allocation of the runtime itself show up directly in the measurements.

\subsubsection{Kernel Launch}\label{sec:7-12-2}

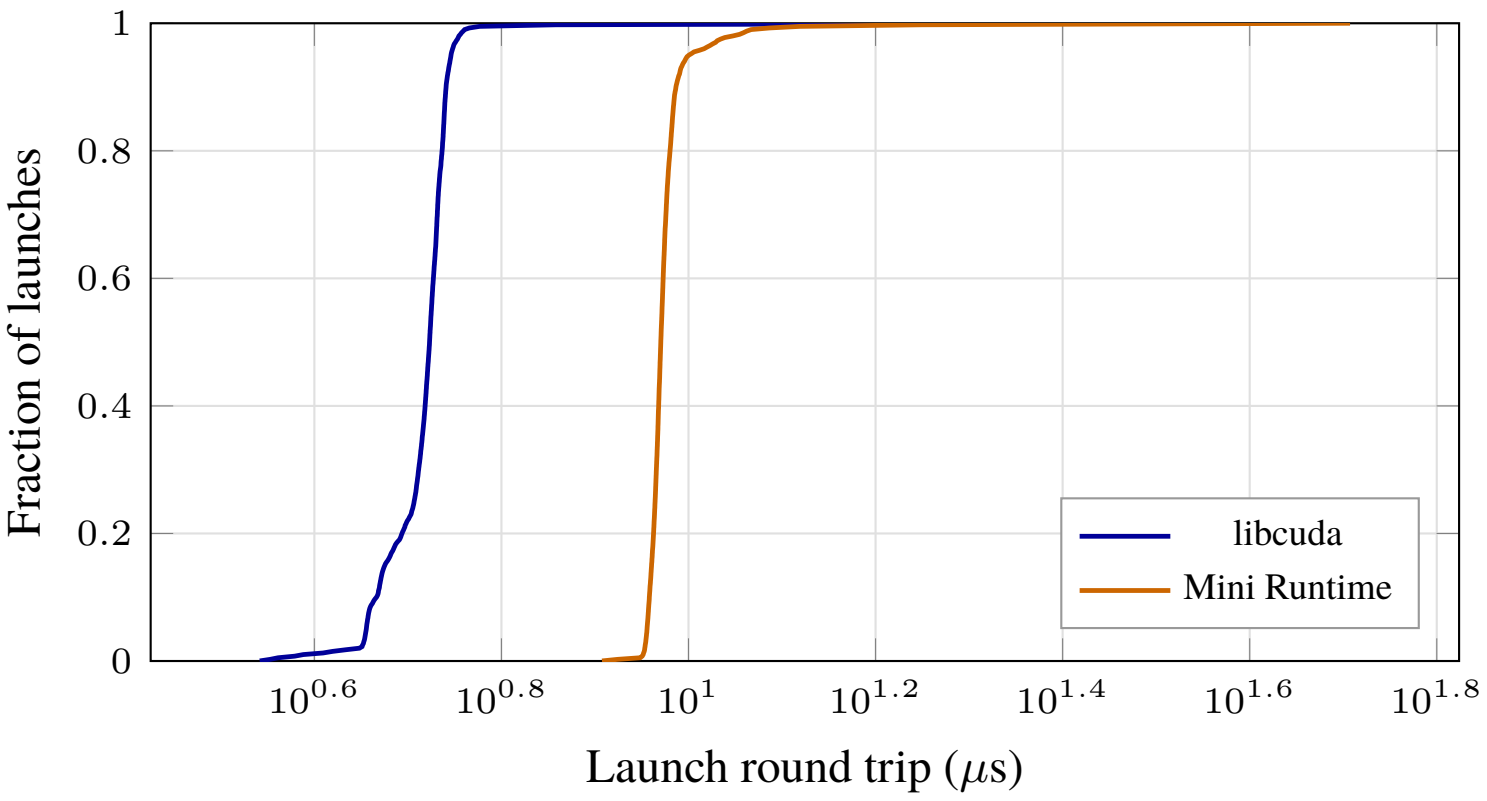
\begin{figure}[H]
  \centering
\begin{tikzpicture}
  \begin{axis}[
      width=0.62\linewidth, height=58mm,
      xmode=log,
      xlabel={Launch round trip ($\mu$s)}, ylabel={Fraction of launches},
      ymin=0, ymax=1,
      grid=major, grid style={black!12},
      tick label style={font=\scriptsize}, label style={font=\footnotesize},
      legend style={font=\scriptsize, draw=black!40, at={(0.97,0.05)}, anchor=south east},
      every axis plot/.append style={line width=0.9pt},
    ]
    \addplot[blue!60!black] table[col sep=comma, x=latency_us, y=fraction] {data/launch_cdf_cuda.csv};
    \addlegendentry{libcuda}
    \addplot[orange!80!black] table[col sep=comma, x=latency_us, y=fraction] {data/launch_cdf_mini.csv};
    \addlegendentry{Mini Runtime}
  \end{axis}
\end{tikzpicture}
  \caption{Distribution of the launch round trip (launch plus synchronize) over 10,000 launches of the add kernel.}\label{fig:bench-launch}
\end{figure}

Figure~\ref{fig:bench-launch} shows the distribution of the round-trip latency of 10,000 consecutive launches of the add kernel. Timing is again done on the application side: from just before the call to \code{cuLaunchKernel} until the following \code{cuCtxSynchronize} returns, that is, the complete round trip of launching a kernel and waiting for it to finish. Reading back and checking the result is outside the timed interval and is done once every 100 launches. The median is 5.3 microseconds for libcuda (99th percentile 5.8 microseconds) and 9.3 microseconds for Mini Runtime (99th percentile 11.7 microseconds). All 10,000 launches succeed, and the GPFIFO wraps around several times during the run.

The gap of about 4 microseconds between the two is real. What is launched here is an empty kernel with a single thread, so the measurement is the fixed overhead of one launch, not the execution time of the kernel. The gap comes from how the QMD is prepared: at every launch Mini Runtime fills in the 4 KiB constant area and the 384-byte QMD again and uploads them with Inline DMA in the same pushbuffer segment (Section~\ref{sec:6-5}), and a single 4096-byte Inline DMA alone takes 6.9 microseconds. The whole round trip of libcuda takes only 5.3 microseconds, which shows that it optimizes the preparation and upload of the QMD and the constant area. Such optimizations are runtime policy; they do not change the launch protocol of Section~\ref{sec:6}, and Mini Runtime does not address them.

\subsection{Current Boundaries of the Implementation}\label{sec:7-13}

Mini Runtime currently covers object initialization, memory mappings on the CPU and the GPU side, GPFIFO submission, the doorbell, semaphores and events, Inline DMA H2D, Copy Engine H2D/D2D, and the loading and launch of a single kernel. The mechanism layer runs on both Ampere and Blackwell; the kernel path and the Driver API hook support only Blackwell (QMD 5.0 of sm\_\allowbreak{}120). Besides the API restrictions listed in Section~\ref{sec:7-3}, the kernel path has the following boundaries:

\begin{itemize}
  \item a module handles only one kernel;
  \item the only relocation handled is \code{R\_\allowbreak{}CUDA\_\allowbreak{}64} for the address of a global variable;
  \item the shared memory size and SM configuration in the QMD, the per-thread local memory and the prefix of bank 0 use values fixed for this example: the shared memory size is not read from the cubin, and the stack requirement (0 in this example) is not included in the per-thread local size;
  \item dynamic shared memory, parameter passing through \code{extra} and PTX JIT are not supported;
  \item there are no streams; all submissions are executed synchronously on a single channel.
\end{itemize}

General stream scheduling and full compatibility with the cudart API are a different dimension of work.

\section{Limitations and Related Work}\label{sec:8}

\subsection{System Directions for Further Evaluation}\label{sec:8-1}

An independent Mini Runtime provides a controlled baseline for later system optimization. The comparison in Section~\ref{sec:7-12} shows a gap of about 4 microseconds between the two runtimes in the fixed overhead of a kernel launch. It comes from how the QMD and the constant area are prepared and uploaded, and is room for optimization at the level of runtime policy, which we will address in dedicated follow-up work.

\subsection{Limitations and Future Work}\label{sec:8-2}

\begin{itemize}
  \item The ioctl ABI is closely tied to the KMD version; Mini Runtime does not run on KMDs other than the versions used in this paper (570.195.03 and 595.84).
  \item The kernel path covers only one kernel with a single CTA and no shared memory, on the Blackwell generation only. Scheduling of multiple CTAs, shared memory configuration, the fields related to occupancy, QMD 3.0 on Ampere and PTX JIT are not covered yet.
  \item The main experiments and data were obtained with the 595 driver; other driver versions may differ.
  \item Stream scheduling and policies for multiple channels are also out of scope.
\end{itemize}

\subsection{Related Work}\label{sec:8-3}

NVIDIA open-gpu-doc~\cite{nv-open-gpu-doc} provides the PBDMA and RAM command formats and the QMD header; open-gpu-kernel-modules~\cite{nv-open-gpu-kernel-modules} provides the RM objects, the control commands and the class headers; the CUDA programming guide~\cite{cuda-programming-guide} defines the API semantics. They give local definitions. What this paper adds is how the production CUDA Runtime combines these definitions into objects, addresses and a submission flow.

Yan et al.~\cite{yan2026revealing} parse the GPFIFO and the pushbuffer with the doorbell write as the boundary, aiming at performance attribution of CPU-GPU run-time behaviour. Our focus is different: we look at the construction of RM objects and the relations between addresses, test the submission rules with an independent implementation, and additionally cover the cubin and the QMD. Bakita and Anderson~\cite{bakita2024demystifying,bakita2023partitioning} read the hardware scheduling state from the kernel side and modify QMD fields to partition SMs, which is work in the literature that manipulates the QMD directly. A security analysis in the area of confidential computing~\cite{blueprint2025} describes the submission flow of UVM's Copy Engine channels, which agrees with the model of Section~\ref{sec:5}.

Gdev~\cite{kato2012gdev} implemented an open-source CUDA Runtime on top of nouveau/PSCNV for earlier hardware. nouveau and Mesa NVK~\cite{mesa-nvk} implement an independent resource management and command submission path for NVIDIA GPUs, with the goal of building a usable open-source driver. Compared with these implementations, our contribution is to organize objects, addresses, submission and kernel launch into one systematic model, and to compare libcuda and an independent implementation with the same host program. On cubin metadata, CuAssembler~\cite{cuassembler} and community articles~\cite{blog-cuda-binaries,blog-cuda-kernel} already describe \code{.nv.info} and the kernel launch flow.

Research on GPU microarchitecture often infers execution characteristics from microbenchmarks~\cite{jia2019turing,abdelkhalik2022ampere,luo2024hopper,jarmusch2025blackwell}; this paper is concerned with the user-mode submission mechanism itself and its validation at the level of an implementation.

\section{Conclusion}\label{sec:9}

This paper has presented the end-to-end mechanism on NVIDIA GPUs from object initialization through command submission to kernel launch, and validated it with a user-mode runtime that depends only on the public interface of nvidia.ko.

On the mechanism side we reach four conclusions, which answer the first three questions of Section~\ref{sec:1-2}: the first two concern the resource model, and the last two concern the submission protocol and kernel execution respectively.

\begin{itemize}
  \item Building a channel that can accept submissions requires a client, a device, a VA space, a TSG, a channel, engine objects and a usermode object. When they are created may vary; what must be satisfied is only the dependency order between the objects.
  \item For a piece of memory to take part in the submission path, it needs three identities at the same time, RM handle, CPU VA and GPU VA: the CPU writes through the CPU VA, the GPU reads through the GPU VA, and the two are related through the handle.
  \item After initialization, submission no longer goes through the kernel: the CPU writes, in order, the pushbuffer, a GPFIFO entry, GPPut and the doorbell. That a command has been fetched does not mean that it has finished executing; the latter has to be determined separately with a semaphore.
  \item Kernel launch reuses the same submission protocol; the only difference is where the operands are. The pushbuffer holds only the address of the QMD, and the code, the parameters and the completion address of the kernel are all delivered indirectly through the QMD.
\end{itemize}

The fourth question is whether these rules can support an independent implementation, and the answer is yes. Mini Runtime uses only the public interface of nvidia.ko and does not depend on the closed-source CUDA libraries. On Ampere it performs initialization, command submission, semaphore synchronization and data copies. On Blackwell it supports QMD 5.0 and runs a simple unmodified CUDA program, and for 8 sets of inputs the results of the kernel match libcuda. The performance comparison with libcuda shows that, on registered host memory, the latency and bandwidth of data copies are essentially the same for both. The fixed overhead of launching an empty kernel is 9.3 microseconds, about 4 microseconds more than libcuda; the gap comes from how the QMD is prepared and uploaded, and also points to a direction for later optimization.

These results show that, on the hardware and driver versions tested, the CUDA submission channel can be implemented independently using only the public kernel interface. The limitations of this paper and future work are discussed in Section~\ref{sec:8-2}.

\end{document}